\pdfoutput=1
\documentclass[aps,prl,reprint,superscriptaddress,amsmath,amssymb,nofootinbib]{revtex4-2}
\usepackage{graphicx}
\usepackage[utf8]{inputenc}
\usepackage[T1]{fontenc}
\usepackage{dsfont}
\usepackage{booktabs}
\usepackage{remreset}
\usepackage{hyperref}
\hypersetup{hidelinks}

\newcommand{\rbf}{\mathbf{r}}
\newcommand{\kbf}{\mathbf{k}}
\newcommand{\pbf}{\mathbf{p}}
\newcommand{\qbf}{\mathbf{q}}
\newcommand{\Gbf}{\mathbf{G}}
\newcommand{\Kbf}{\mathbf{K}}
\newcommand{\Mbf}{\mathbf{M}}
\newcommand\abs[1]{\left|#1\right|}
\newcommand{\up}{\uparrow}
\newcommand{\dw}{\downarrow}
\newcommand{\Top}{\mathcal T}
\newcommand{\ket}[1]{|#1\rangle}
\newcommand{\expect}[1]{\langle #1\rangle}
\newcommand{\abf}{\mathbf{a}}
\newcommand{\bbf}{\mathbf{b}}
\newcommand{\bra}[1]{\langle #1|}
\newcommand{\dg}{\dagger}
\newcommand{\half}{\tfrac{1}{2}}
\makeatletter
\newcommand{\paragraphlabel}[1]{\phantomsection\edef\@currentlabel{\thesection}\label{#1}}
\makeatother

\makeatletter
\let\saved@listindent\set@listindent
\newcommand{\SkipContents}{\let\saved@contentsline\contentsline \let\contentsline\@gobblefour}
\newcommand{\KeepContents}{\let\contentsline\saved@contentsline}
\newcommand{\SaveFrontMatter}{%
  \let\saved@affiliation\affiliation \let\saved@author\author \let\saved@email\email
  \let\saved@thanks\thanks \let\saved@maketitle\maketitle \let\saved@arstrut\@arstrut}
\newcommand{\StartSupplement}{%
  \onecolumngrid
  \clearpage
  \@booleanfalse\twocolumn@sw \onecolumn@grid@setup
  \def\title@column##1{\minipagefootnote@init{\let\label\@gobble##1}\minipagefootnote@foot}%
  \let\set@footnotewidth\set@footnotewidth@one
  \let\compose@footnotes\compose@footnotes@one
  \let\close@column\newpage
  \fussy \emergencystretch8\p@
  \let\set@listindent\saved@listindent
  \global\let\@arstrut\saved@arstrut
  \frontmatter@init
  \let\affiliation\saved@affiliation \let\author\saved@author \let\email\saved@email
  \let\thanks\saved@thanks \let\maketitle\saved@maketitle
  \let\saved@citex\@citex
  \def\@citex[##1][##2]##3{\@fileswfalse\saved@citex[##1][##2]{##3}\@fileswtrue}%
  \setcounter{equation}{0}\setcounter{footnote}{0}%
  \renewcommand{\theHequation}{S\arabic{equation}}%
  \renewcommand{\theHfigure}{S\arabic{figure}}%
  \renewcommand{\theHtable}{S\arabic{table}}}
\newenvironment{SupplementBibliography}{%
  \let\saved@label\label
  \def\label##1{\saved@label{SM-##1}}%
  \def\@bibsetup##1{\setlength{\topsep}{\z@}\NATx@bibsetnum{\ref{SM-LastBibItem}}}}{}
\makeatother

\begin{document}

\title{\texorpdfstring{$\mathcal{PT}$}{PT}-symmetric Spin Textured Wigner Crystals}

\author{Huu-Thong Le}
\affiliation{Department of Physics, The Pennsylvania State University, University Park, Pennsylvania 16802, USA}

\author{Mu-Yang Chen}
\affiliation{Department of Physics, The Pennsylvania State University, University Park, Pennsylvania 16802, USA}

\author{Wangqian Miao}
\affiliation{Department of Physics, The Pennsylvania State University, University Park, Pennsylvania 16802, USA}
\affiliation{Center for Theory of Emergent Quantum Matter,
The Pennsylvania State University, University Park, Pennsylvania 16802, USA}

\author{Chaoxing Liu}
\email{cxl56@psu.edu}
\affiliation{Department of Physics, The Pennsylvania State University, University Park, Pennsylvania 16802, USA}
\affiliation{Center for Theory of Emergent Quantum Matter, The Pennsylvania State University, University Park, Pennsylvania 16802, USA}

\date{December 30, 2026}

\begin{abstract}
Quantum geometry can reshape Wigner crystallization when time-reversal symmetry is broken. Using Hartree--Fock theory, we study Wigner crystals (WCs) in a time-reversal-symmetric spinful two-dimensional $\lambda$-jellium model.
We find WCs with in-plane spin vortex--antivortex textures and no net magnetization emerging between electron liquids and out-of-plane ferromagnetic WCs. These spin-textured WCs preserve combined inversion and time-reversal, and lower Fock energy by reducing the quantum distance of their Kramers-degenerate bands, governed at small transfer momenta by non-Abelian quantum geometry.
\end{abstract}

\SaveFrontMatter
\maketitle

{\it Introduction -}
A Wigner crystal (WC) is an electronic phase in which electrons spontaneously form a periodic spatial arrangement due to their mutual Coulomb repulsion~\cite{Wigner1934}.
At sufficiently low electron densities, the Coulomb energy saved by separating electrons outweighs the kinetic-energy cost of localization, leading to crystallization~\cite{Spivak2010,Zhou2026,TanatarCeperley1989}.
Early experimental evidence emerged in electron layers on liquid helium and GaAs/AlGaAs heterostructures~\cite{GrimesAdams1979,Andrei1988,MonarkhaSyvokon2012}.
In recent years, interest in Wigner crystallization has been renewed by the realization of WCs in atomically thin semiconductors and moir\'e heterostructures~\cite{Smolenski2021,Zhou2021,Li2021,Regan2020,Xu2020,Munyan2024}. These platforms offer control over the competition between kinetic and Coulomb energies through electrostatic gating and moir\'e band engineering~\cite{Tang2022WignerMott,Zong2025Melting,Zhou2026}, while optical spectroscopy and real-space imaging provide new ways to investigate electronic charge order and its melting~\cite{Zhou2026,Tsui2024,Sung2025}.

Beyond band dispersion, the electronic properties of these two-dimensional systems depend on quantum geometry (QG)~\cite{Torma2023,Yu2025,Verma2026}, characterized by the quantum metric and Berry curvature~\cite{ProvostVallee1980,Berry1984,Xiao2010,Liu2025Review,Gao2026Review}.
QG underlies diverse electronic responses~\cite{Serlin2020,Xiao2012SpinValley,Mak2014Valley,Ma2019NLHall,Gao2023MetricHall,Kaplan2022PV,Xu2018BCD,Ghosh2024Optics,Wang2023MetricTransport} and influences correlated-electron phenomena~\cite{Yu2025,Liu2025Review}, including superconductivity~\cite{PeottaTorma2015,Julku2016,Xie2020,Tanaka2025}, exciton condensation~\cite{Hu2022Exciton} and supersolidity~\cite{Miao2026Supersolid}, ferromagnetism~\cite{WuDasSarma2020,Bernevig2021TBGExcitations,Chen2026GeometricDipole}, fractional Chern insulators~\cite{Ledwith2020FCI,Ledwith2023Vortexability,Abouelkomsan2023,Wang2024FCI}, and Wigner crystallization~\cite{Soejima2025,TanDevakul2024,Dong2026Metallic,Feng2026,Joy2025,Kim2026Exchange,Zverevich2026,Desrochers2026,Zhuang2026Hollow}.
$U(1)$ Berry curvature modifies electron localization and the energetics of Wigner crystallization, favoring anomalous Hall crystals in systems with either explicit~\cite{TanDevakul2024,Soejima2025,MiaoLi2026ElectronicCrystals,Guo2025} or spontaneous~\cite{Miao2026TopologicalCrystals,Shi2026ChargeTransfer} time-reversal symmetry breaking, as well as self-doped metallic crystals~\cite{Dong2026Metallic,Feng2026}. It also influences spin exchange~\cite{Joy2025,Kim2026Exchange} and the formation of local spin-triplet pairs~\cite{Zverevich2026}.

In spinful electron systems preserving both time-reversal and spatial-inversion, their combined action enforces a twofold band degeneracy at every crystal momentum (Kramers degeneracy)~\cite{Kramers1930,Wigner1932} and requires the total $U(1)$ Berry curvature of each Kramers doublet to vanish throughout the Brillouin zone~(BZ)~\cite{FuKane2007}. Despite the vanishing $U(1)$ Berry curvature, these Kramers doublets can host non-Abelian QG, characterized by a quantum metric and an $SU(2)$ Berry curvature acting within the two-dimensional degenerate subspace~\cite{WilczekZee1984,Ma2010,Lim2026Quaternion,Zhao2026SecondChern,Hwang2026Quaternionic}. Previous studies have connected the geometry of degenerate bands to spin Hall transport~\cite{Murakami2004SU2}, coherent interband dynamics~\cite{Culcer2005Coherent}, axion magnetoelectric responses in three-dimensional insulators~\cite{QiHughesZhang2008,Essin2009Axion}, and flat-band superfluid stiffness~\cite{MeraMitscherling2022}, while recent work has identified non-Abelian geometric conditions for constructing fractional topological-insulator wave functions~\cite{Azam2026WilsonLoop}. In rhombohedral multilayer graphene, Fock exchange can drive the spontaneous formation of a doubly degenerate non-Abelian Chern band at filling $\nu=2$~\cite{Uchida2026}. These developments raise the question of how non-Abelian QG shapes Wigner crystallization in interacting spinful electron systems and influences the spatial distribution of electron spins.

Here, we study crystallization of interacting electrons in systems with both time-reversal and inversion symmetries, whose Kramers-degenerate bands can generally host non-Abelian QG.
Using self-consistent Hartree--Fock (HF) calculations, we establish the phase diagram of a representative model and identify three distinct spin-textured WCs with in-plane vortex--antivortex lattices.
We further show how quantum distance and non-Abelian QG govern the competition between different magnetic orders through the Fock energy.

{\it Model Hamiltonian and phase diagram -}
We consider a time-reversal-invariant spinful extension of the two-dimensional $\lambda$-jellium model~\cite{Soejima2025,Nakatsuji2026Z2}. Each electron carries a physical spin and two internal orbital components, with Pauli matrices $\sigma_\mu$ and $\tau_\mu$ acting in the respective two-dimensional spaces ($\mu=x,y,z$). Lengths are measured in units of $a=(\pi n_e)^{-1/2}$, where $n_e$ is the electron density, and energies in effective Rydbergs. The Hamiltonian is
\begin{equation}
H=\sum_{i=1}^{N}h_{\mathrm{TR}}(-i\nabla_i)
+\sum_{i<j}\frac{2}{r_s|\mathbf r_i-\mathbf r_j|},
\label{eq:model-hamiltonian}
\end{equation}
where $N$ is the number of electrons, $\mathbf r_i$ the position of electron $i$, and $r_s=a/a_0$, with $a_0$ the effective Bohr radius. A uniform positive background is implicitly included to ensure charge neutrality. The single-particle Hamiltonian is block diagonal in physical spin, $h_{\mathrm{TR}}(\mathbf q)=\operatorname{diag}[h_+(\mathbf q),h_-(\mathbf q)]$, where each $2\times2$ block $h_s(\mathbf q)$ acts on the two orbital components, with $s=+1$ ($-1$) for spin up (down). The spin-up block of the $\lambda$-jellium model~\cite{Soejima2025} is
$h_+(\mathbf q)=[q^2/r_s^2+\tfrac{\Delta}{2}(1+\lambda^2q^2)]\mathds 1_2+\tfrac{\Delta}{2}(\lambda^2q^2-1)\tau_z-\Delta\lambda(q_x\tau_x+q_y\tau_y)$,
where $\mathbf q=(q_x,q_y)$ is momentum in units of $a^{-1}$, $q=|\mathbf q|$, and $\mathds 1_2$ is the identity in orbital space. The gap scale is $\Delta>0$, and $\lambda\ge0$ controls the orbital wave functions.
Time reversal $\Top=i\sigma_yK$, with $K$ complex conjugation, commutes with $H$ when $h_-(\mathbf q)=h_+^*(-\mathbf q)$, which fixes the form of $h_-$. We project onto the lower band of each spin in the limit $\Delta\to\infty$. Each lower band has the parabolic dispersion $q^2/r_s^2$ and the orbital spinor $\zeta^s_{\mathbf q}\propto(1,s\lambda q_s)^T$, with $q_\pm=q_x\pm iq_y$.

Besides $\Top$ and global charge rotations $U(1)_c$, the Hamiltonian Eq.~\eqref{eq:model-hamiltonian} preserves the spin-spatial symmetry group
$\mathcal G_H=U(1)_{S_z}\rtimes E(2)$,
where $U(1)_{S_z}$ denotes spin rotations about $z$ and $E(2)=\mathbb R^2\rtimes O(2)$ is the planar Euclidean group of translations, rotations, and reflections. In two dimensions, inversion \mbox{$\mathcal P:\mathbf r\mapsto-\mathbf r$} corresponds to a spatial rotation by $\pi$, leaving the physical spin unchanged. Since $(\mathcal P\Top)^2=-1$, the noninteracting bands are Kramers degenerate at every momentum. Further details of the model Hamiltonian and spin-spatial symmetry are given in the Supplemental Material (SM)~\cite[Sec.~\ref{sm:model-symmetry}]{SM}.

\begin{figure}[!tbp]
\centering
\includegraphics[width=\linewidth]{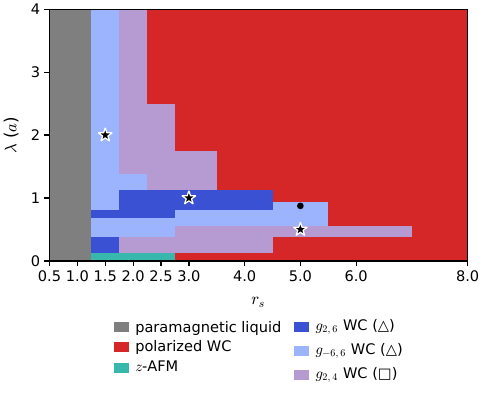}
\caption{\textbf{Hartree--Fock phase diagram.} Ground state on the window $0.5\le r_s\le8$ and $0\le\lambda\le4$. Each region carries the phase of the nearest sampled point; boundaries are drawn halfway between neighboring samples and are guides to the eye, not calculated transitions. In the legend, $\triangle$ and $\square$ mark the triangular and square lattices. The black dot near the phase boundaries marks a point where a different state has the lowest energy~\cite[Sec.~\ref{sm:atlas}]{SM}. Stars mark the ground states of Fig.~\ref{fig:afm}(a--c, e--g), where the $g_{m,n}$ definition is presented.}
\label{fig:phase-diagram}
\end{figure}

We obtain the phase diagram of the Hamiltonian defined in Eq.~\eqref{eq:model-hamiltonian}, as shown in Fig.~\ref{fig:phase-diagram}, from self-consistent Hartree--Fock calculations allowing noncollinear magnetic order, by comparing the energies of candidate crystalline states on triangular and square lattices with one or two electrons per unit cell with those of uniform liquids. Further details of the HF calculations, benchmarks, and stability analysis are provided in the SM~\cite[Secs.~\ref{sm:numerics} and~\ref{sm:atlas}]{SM}. At $\lambda=0$, the model reduces to conventional spinful two-dimensional jellium~\cite{Bernu2011,Guo2025}. Along this line in Fig.~\ref{fig:phase-diagram}, increasing $r_s$ takes the system from a paramagnetic liquid (gray) through antiferromagnetic WCs (green) to a fully out-of-plane spin-polarized WC (red). For finite $\lambda$, the small-$r_s$ region remains a paramagnetic liquid, while the large-$r_s$ region hosts fully spin-polarized WCs (red), including trivial insulators, anomalous Hall insulators, and metallic crystals, as in spinless $\lambda$-jellium~\cite{Soejima2025,Desrochers2026,Feng2026}.

\begin{figure*}[!tbp]
\centering
\includegraphics[width=\textwidth]{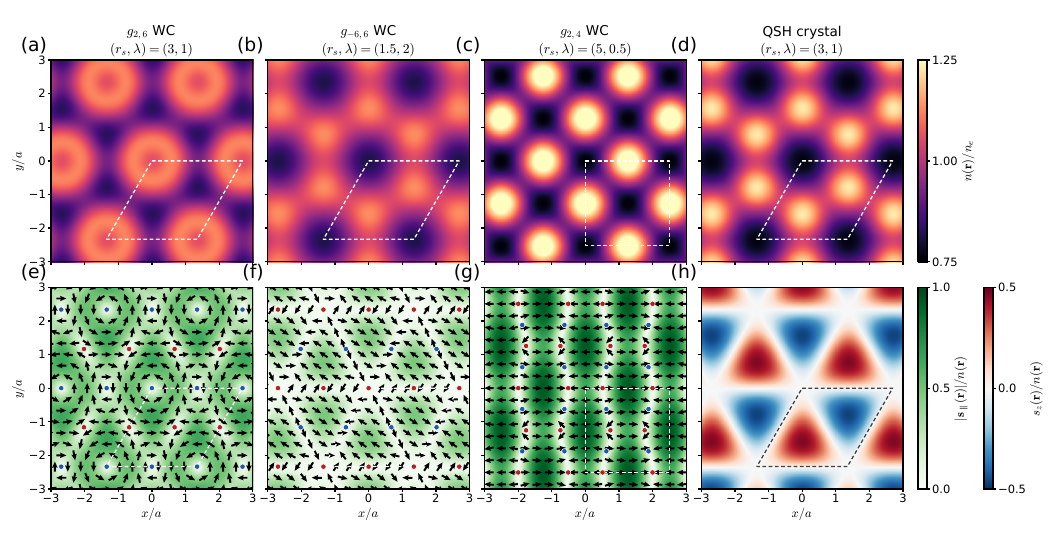}
\caption{\textbf{Spin-textured WCs and the quantum spin Hall crystal.} The first three columns show the ground states at $(r_s,\lambda)=(3,1)$, $(1.5,2)$ and $(5,0.5)$, and the fourth the quantum spin Hall (QSH) crystal of the triangular $\nu=2$ unit cell at $(r_s,\lambda)=(3,1)$, collinear along $z$ with $C_\up=1=-C_\dw$. (a--d) Charge density $n/n_e$. (e--g) In-plane spin density $|\mathbf s_\parallel|/n$ (green) and its direction (black arrows of equal length); blue and red dots mark vortex (winding $+1$) and antivortex (winding $-1$) cores. (h) Spin density $s_z/n$ of the QSH crystal, which has no in-plane spin. The outlined unit cell has its upper-left corner on $\rbf_0$, the origin of the axes. Figure~\ref{fig:em-textures-bands} in the End Matter enlarges the textures of (e--g) and shows the Hartree--Fock bands.}
\label{fig:afm}
\end{figure*}

Between these two regimes, the additional spin degree of freedom stabilizes WCs with in-plane spin textures (dark and light blue for the triangular lattice, purple for the square lattice). The fully spin-polarized WCs have $\nu=1$ and all three spin-textured WCs shown in Fig.~\ref{fig:afm}(a-c) have $\nu=2$, where $\nu$ denotes the number of electrons per unit cell. For $\lambda>0$, their in-plane spin polarization forms a vortex--antivortex lattice with zero net magnetization (Fig.~\ref{fig:afm}). Below, we focus on all three spin-textured WCs, distinguished by their lattice geometries and combined spin--spatial symmetries.

{\it Spin-textured WCs -}
Fig.~\ref{fig:afm}(a--c, e--g) shows the normalized charge density $n(\mathbf r)/n_e$ and in-plane spin density $\mathbf s_\parallel(\mathbf r)/n(\mathbf r)$ at representative points (stars in Fig.~\ref{fig:phase-diagram}) in three spin-textured WC phases. The charge density forms a triangular lattice of ring-shaped distributions, each containing two electrons, in Fig.~\ref{fig:afm}(a), a honeycomb lattice in Fig.~\ref{fig:afm}(b), and a square lattice in Fig.~\ref{fig:afm}(c). For all WCs in Fig.~\ref{fig:afm}(a--c), the out-of-plane spin density vanishes identically, $s_z(\mathbf r)=0$. The in-plane spin textures form vortex--antivortex lattices [Figs.~\ref{fig:afm}(e--g) and~\ref{fig:em-textures-bands}(a--c)]. Each charge ring in Fig.~\ref{fig:afm}(a) encloses a vortex, whereas each honeycomb hexagon in Fig.~\ref{fig:afm}(b) encloses an antivortex at its center. The remaining vortex and antivortex cores lie at the midpoints of nearest-neighbor bonds between these centers. In the square WC, vortices lie at the midpoints of nearest-neighbor bonds between charge maxima, while antivortices lie along next-nearest-neighbor bonds.

All three spin-textured WCs spontaneously break time-reversal symmetry $\Top$ but preserve the combined $\mathcal P\Top$ symmetry. We place the origin $\rbf_0$ at the center of a charge ring in Fig.~\ref{fig:afm}(a), of a honeycomb hexagon in Fig.~\ref{fig:afm}(b), and of a square of four neighboring charge maxima in Fig.~\ref{fig:afm}(c). In the two triangular WCs the inversion center of $\mathcal P\Top$ can be chosen at $\rbf_0$. In the square WC, the inversion center instead coincides with a vortex core [Fig.~\ref{fig:afm}(g)]. Since $(\mathcal P\Top)^2=-1$, the Hartree--Fock bands remain Kramers degenerate at every momentum despite the magnetic order [Fig.~\ref{fig:em-textures-bands}(d--f)]~\cite[Sec.~\ref{sm:spin-textured}]{SM}.

Although two triangular WCs in Fig.~\ref{fig:afm}(a,b) exhibit different charge distributions, both ring-shaped and honeycomb charge distributions can occur in either phase~\cite[Sec.~\ref{sm:spin-textured}]{SM}. The two phases are instead distinguished by their combined spin--spatial rotational symmetries~\cite[Sec.~\ref{sm:spin-textured}]{SM}. Remarkably, despite the intrinsic spin--orbit coupling, the symmetry group $\mathcal G_H$ retains a continuous $U(1)_{S_z}$ symmetry, allowing independent spin and spatial rotations about the $z$ axis. Following the spin-space-group notation~\cite{Brinkman1966,Xiao2024SSG,Chen2024SSG,Jiang2024SSG}, we denote a spin rotation $U_z(2\pi/m)$ about $z$ combined with a spatial rotation $\mathcal R_{2\pi/n}$ about $\rbf_0$ by $g_{m,n}\equiv U_z(2\pi/m)\,\mathcal R_{2\pi/n}$. While both charge densities possess sixfold rotational symmetry about $\rbf_0$, the full electronic states are invariant under $g_{2,6}$ and $g_{-6,6}$, respectively. Specifically, the state of Fig.~\ref{fig:afm}(a,e) is invariant under a spatial rotation by $\pi/3$ about $\rbf_0$ only together with a spin rotation by $\pi$, and that of Fig.~\ref{fig:afm}(b,f) with $-\pi/3$. These distinct symmetries allow lowest-order spin windings of $+1$ and $-1$ around $\rbf_0$, respectively~\cite[Sec.~\ref{sm:spin-textured}]{SM}, consistent with the vortex and antivortex observed in Fig.~\ref{fig:afm}(e,f). All three WCs also possess the symmetry $U_z(\pi)\Top$, which requires $s_z(\mathbf r)=0$.
The spin composition of the occupied orbitals of the triangular spin-textured WCs can be described by a zone-edge model that keeps one plane wave per spin at the center, the corners and the edge midpoints of the Brillouin zone (End Matter and SM~\cite[Sec.~\ref{sm:zone-edge}]{SM}).

To illustrate the energetic competition among different WCs, we take $(r_s,\lambda)=(3,1)$ as a representative example, where the $g_{2,6}$ WC is the ground state (Fig.~\ref{fig:phase-diagram}), and list in Table~\ref{tab:three-states} the Hartree--Fock energy per electron measured from this ground state, $\Delta E = E - E_{g_{2,6}}$, and its kinetic, Hartree and Fock parts, $\Delta E_{\mathrm{kin}}$, $\Delta E_{\mathrm H}$ and $\Delta E_{\mathrm F}$, for the $g_{-6,6}$ WC, the square $g_{2,4}$ WC and the quantum spin Hall (QSH) crystal.
The QSH crystal exhibits a honeycomb charge distribution, with opposite out-of-plane spin polarizations on the two sublattices [Fig.~\ref{fig:afm}(d,h)]. Each spin occupies a Chern band with $C_\up=-C_\dw=1$, yielding a quantized spin Hall response despite broken $\Top$. The QSH crystal is unstable against turning the spins into the plane~\cite{Nakatsuji2026Z2}.
The three in-plane spin-textured WCs are close in energy, with $\Delta E\approx 0.23$ and $1.65$~mRy for the $g_{-6,6}$ and $g_{2,4}$ WCs, respectively. In contrast, the out-of-plane QSH crystal lies substantially higher in energy, with $\Delta E\approx 10.35$~mRy (Table~\ref{tab:three-states}).

The Fock energy is the main term that drives the spins from out of the plane into the plane.
The Berry curvature makes the Fock energy of two localized orbitals with opposite spin moments depend on their direction, vanishing for moments along $z$ and lowest for moments in the plane (End Matter and SM~\cite[Sec.~\ref{sm:berry-anisotropy}]{SM}).
Compared with the $g_{2,6}$ WC, the QSH crystal has a similar Hartree energy ($\Delta E_{\mathrm H}\approx 1.58$~mRy) and a lower kinetic energy ($\Delta E_{\mathrm{kin}}\approx -24.60$~mRy), but its higher Fock energy ($\Delta E_{\mathrm F}\approx 33.37$~mRy) outweighs its lower kinetic energy (Table~\ref{tab:three-states}).

\begin{table}[!tbp]
\caption{\textbf{The Fock energy favors the spin-textured WCs.} Hartree--Fock energy per electron of three crystals above the $g_{2,6}$ WC, $\Delta E$, and its kinetic, Hartree and Fock parts, $\Delta E_{\mathrm{kin}}$, $\Delta E_{\mathrm H}$ and $\Delta E_{\mathrm F}$, in mRy. The $g_{2,6}$ WC, the QSH crystal and the $g_{-6,6}$ WC have the triangular $\nu=2$ unit cell, the $g_{2,4}$ WC the square $\nu=2$ unit cell. Parameters: $(r_s,\lambda)=(3,1)$, momentum mesh $12\times12$.}
\label{tab:three-states}
\begin{ruledtabular}
\begin{tabular}{lcccc}
State & $\Delta E$ & $\Delta E_{\mathrm{kin}}$ & $\Delta E_{\mathrm H}$ & $\Delta E_{\mathrm F}$ \\
\hline
QSH crystal & $10.35$ & $-24.60$ & $1.58$ & $33.37$ \\
$g_{2,4}$ WC & $1.65$ & $-0.98$ & $0.94$ & $1.69$ \\
$g_{-6,6}$ WC & $0.23$ & $-0.74$ & $0.61$ & $0.37$ \\
\end{tabular}
\end{ruledtabular}
\end{table}

{\it Quantum distance and QG -}
We express the Fock-energy difference per electron between the QSH crystal and the $g_{2,6}$ WC in terms of the quantum distance as
$\Delta E_{\mathrm F}=\frac{1}{2N\mathcal A}\sum_{\mathbf k,\mathbf q\ne\mathbf 0} V(\mathbf q)\,\Delta d^2(\mathbf k,\mathbf q)$~\cite[Sec.~\ref{sm:exchange-distance}]{SM},
where $\Delta d^2=d_{\mathrm{QSH}}^2-d_{g_{2,6}}^2$ is the difference in squared quantum distances at fixed $\mathbf k$ and $\mathbf q$. For each WC, the squared quantum distance between the occupied subspaces at $\mathbf k$ and $\mathbf k+\mathbf q$ is
$d^2(\mathbf k,\mathbf q)=2-\sum_{n,m=1}^{2}\left|\langle u_{n\mathbf k}|u_{m,\mathbf k+\mathbf q}\rangle\right|^2$~\cite{MarzariVanderbilt1997},
where $\ket{u_{n\mathbf k}}$ is the cell-periodic part of the $n$th Hartree--Fock Bloch eigenstate, normalized over one unit cell, and $n,m$ label the two occupied bands.
The crystal momentum $\mathbf k$ spans the first BZ of the WC, while $\mathbf q$ runs over all nonzero momentum transfers, including those outside this zone.
Here $N$ is the number of electrons, $\mathcal A$ is the system area, and $V(\mathbf q)=4\pi/(r_s|\mathbf q|)$ is the Fourier transform of the Coulomb interaction in Eq.~\eqref{eq:model-hamiltonian}.

\begin{figure}[!tbp]
\centering
\includegraphics[width=\linewidth]{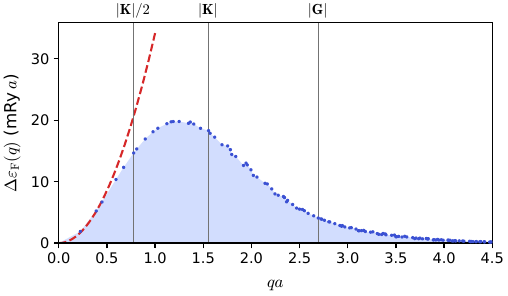}
\caption{\textbf{Momentum-resolved Fock energy difference.} Fock energy difference per electron per unit momentum-transfer magnitude, $\Delta\varepsilon_{\mathrm F}(q)$, between the QSH crystal and the $g_{2,6}$ WC. The dots represent the direct HF calculation, and the red dashed curve shows the quadratic prediction from the quantum metric. The shaded area reproduces $\Delta E_{\mathrm F}$ in Table~\ref{tab:three-states} to within 0.2\%. Vertical lines indicate $|\mathbf K|/2$, $|\mathbf K|$, and $|\mathbf G|$ of the triangular $\nu=2$ unit cell. Parameters: $(r_s,\lambda)=(3,1)$, momentum mesh $12\times12$.}
\label{fig:exchange-transfer}
\end{figure}

To resolve the Fock energy difference by momentum-transfer magnitude $q=|\mathbf q|$, we define $\Delta\varepsilon_{\mathrm F}(q)=\frac{qV(q)}{4\pi N}\sum_{\mathbf k}\langle\Delta d^2(\mathbf k,\mathbf q)\rangle_q$, where $\langle\cdots\rangle_q$ denotes the angular average over momentum transfers of magnitude $q$~\cite[Sec.~\ref{sm:exchange-distance}]{SM}.
In the continuum limit, $\Delta E_{\mathrm F}=\int_0^\infty dq\,\Delta\varepsilon_{\mathrm F}(q)$.
Figure~\ref{fig:exchange-transfer} shows $\Delta\varepsilon_{\mathrm F}(q)$, which increases quadratically at small $q$, reaches a maximum near $qa\approx1.3$, and gradually approaches zero at large $q$.
The positive $\Delta\varepsilon_{\mathrm F}(q)$ indicates that the spin-textured WC has a smaller average squared quantum distance than the QSH crystal at each $q$, leading to a lower Fock energy.

The quadratic dependence of $\Delta\varepsilon_{\mathrm F}(q)$ at small $q$ originates from the quantum metric~\cite{ProvostVallee1980,Ma2010}.
Expanding the squared quantum distance yields $d^2(\mathbf k,\mathbf q)=\sum_{i,j=x,y}g_{ij}(\mathbf k)q_iq_j+O(q^3)$, where $g_{ij}(\mathbf k)$ is the quantum metric of the occupied Hartree--Fock subspace.
Averaging over momentum-transfer directions, we obtain $\Delta\varepsilon_{\mathrm F}(q)=\frac{q^2}{2Nr_s}\sum_{\mathbf k}\operatorname{tr}\Delta g(\mathbf k)+O(q^4)$. Here, $\operatorname{tr}\Delta g=\Delta g_{xx}+\Delta g_{yy}$, with $\Delta g_{ij}=g_{ij}^{\mathrm{QSH}}-g_{ij}^{g_{2,6}}$.
The quadratic prediction, shown by the red dashed curve in Fig.~\ref{fig:exchange-transfer}, agrees well with the direct HF calculation for $qa\lesssim0.5$. The positive coefficient of $q^2$ indicates that the BZ-averaged trace of the quantum metric is smaller in the spin-textured WC than in the QSH crystal.

The smaller quantum metric of the spin-textured WC can be further understood from the $SU(2)$ Berry curvature.
In the QSH crystal, $C_\up=-C_\dw=1$ implies the topological bound $\int_{\mathrm{BZ}}d^2k\,\operatorname{tr}g(\mathbf k)\geq 2\int_{\mathrm{BZ}}d^2k\,|\mathbf f(\mathbf k)|\geq 4\pi$~\cite{Yu2025WilsonBound,Jankowski2025SpinBounds,Lim2026Quaternion,Zhao2026SecondChern,Hwang2026Quaternionic}, where $\pm|\mathbf f(\mathbf k)|$ are the eigenvalues of the $SU(2)$ Berry curvature~\cite[Sec.~\ref{sm:exchange-distance}]{SM}.
This topological lower bound imposes a minimum quantum distance between nearby occupied subspaces on average, thereby limiting how far the Fock energy of the QSH crystal can be lowered at small $q$. In contrast, the in-plane spin texture breaks $S_z$ conservation, relaxing this topological constraint and allowing a smaller quantum metric and hence a lower Fock energy at small $q$.

{\it Conclusion and discussion -}
In summary, we have identified a family of spin-textured WCs in the spinful $\lambda$-jellium model and revealed how quantum distance and QG favor in-plane spin textures through the Fock energy.
A similar exchange mechanism underlies the formation of annular Fermi liquids in the spinless $\lambda$-jellium model~\cite{Soejima2025}.
There, the system reduces the quantum distance between occupied states by redistributing their momentum-space occupations.
Here, the additional spin degree of freedom associated with the $\mathcal P\Top$-protected Kramers doublet provides a distinct route to lowering the exchange energy through spontaneous spin reorganization.
Our work highlights the role of quantum distance and non-Abelian QG in shaping spontaneous magnetic order and opens a route to engineering spin textures through band geometry.

{\it Note added -} While this manuscript was being written, we became aware of Ref.~\cite{Nakatsuji2026Z2}, which studies the same spinful extension of the $\lambda$-jellium model and also finds the QSH crystal in Hartree--Fock calculations restricted to out-of-plane collinear spin states.

{\it Acknowledgments -}
We thank Abhinava Chatterjee and Saswata Mandal for the helpful discussion.
H.T.L.\ used the Delta system at the National Center for Supercomputing Applications (award OAC 2005572) through allocation PHY260315 from the Advanced Cyberinfrastructure Coordination Ecosystem: Services \& Support (ACCESS) program~\cite{boerner_2023}, which is supported by U.S. National Science Foundation grants \#2138259, \#2138286, \#2138307, \#2137603, and \#2138296.

{\it Declaration of AI usage -}
During the preparation of this work, the authors used Codex (OpenAI) and Claude (Anthropic) to assist with code development, numerical workflows, plotting scripts, and drafting and editing the manuscript text. The authors independently reviewed and verified all theoretical derivations, numerical implementations, and computed results, and take full responsibility for the scientific accuracy and content of the manuscript.

\nocite{Ewald1921,Parry1975,Thouless1960,SeegerPople1977,GiulianiVignale2005,Fukui2005,BrinkmanElliott1966PRSA,LitvinOpechowski1974,Liu2022SpinGroup,Corticelli2022,Smejkal2022,Yu2026FindSpinGroup,Roy2014,OzawaMera2021,Rachel2010,Fang2012}%
\bibliography{main_prl_arxiv}

\clearpage
\onecolumngrid
\section*{End Matter}
\begin{figure}[h!]
\centering
\includegraphics[width=\textwidth]{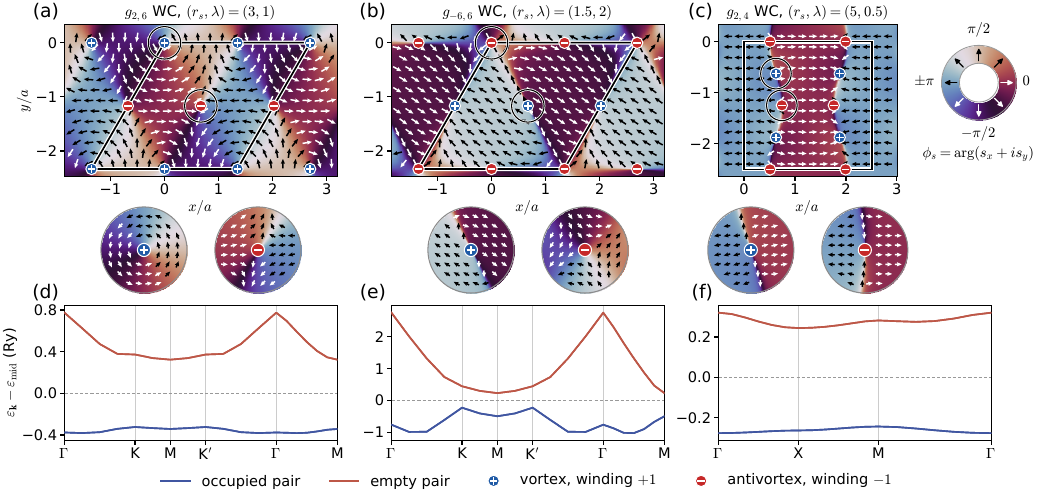}
\caption{\textbf{Spin textures and bands of the three spin-textured WCs of Fig.~\ref{fig:afm}.} (a--c) In-plane spin angle $\phi_s=\arg(s_x+is_y)$ (color wheel) and spin direction (arrows of equal length) over the unit cell outlined in Fig.~\ref{fig:afm} (black lines). Blue circles with $+$ and red circles with $-$ mark vortex and antivortex cores. The discs below each map enlarge the circles around a vortex and an antivortex. (d--f) The four lowest Hartree--Fock bands on the high-symmetry path, measured from the middle of the gap. Parameters as in Fig.~\ref{fig:afm}, momentum mesh $12\times12$.}
\label{fig:em-textures-bands}
\end{figure}
\twocolumngrid

\emph{Spin textures and Kramers degeneracy.}---Figure~\ref{fig:em-textures-bands}(a--c) shows enlarged views of the in-plane spin textures in Fig.~\ref{fig:afm}(e--g). The color encodes the in-plane spin angle, making the locations of vortices and antivortices and their opposite spin windings more apparent. Figure~\ref{fig:em-textures-bands}(d--f) shows the corresponding Hartree--Fock band structures. In all three spin-textured WCs, the two occupied bands and the two lowest unoccupied bands form Kramers pairs separated by an insulating gap.

\emph{Berry curvature turns the spins into the plane.}---On the triangular $\nu=2$ unit cell, let
\begin{equation}
E_\parallel=\min_{m=2,-6}E_{g_{m,6}},\qquad E_z=\min\{E_{z\text{-AFM}},E_{\mathrm{QSH}}\}
\label{eq:em-minima}
\end{equation}
be the energy per electron of the lower of the two spin-textured WCs and that of the lower of two crystals collinear along $z$, the $z$-AFM, a collinear antiferromagnet with $C_\up=0=C_\dw$, and the QSH crystal. The difference $E_z-E_\parallel$ vanishes as $\lambda^4$ at small $\lambda$ and falls as $\lambda^{-4}$ at large $\lambda$. Both laws come from the spin-dependent part of the band form factor, which carries the Berry connection of the band~\cite[Sec.~\ref{sm:berry-anisotropy}]{SM}.

To see how the energy depends on the direction of the spins, consider a spin-compensated crystal with trivial bands, such as the $z$-AFM. Each localized orbital $\ket{\phi_i}$ ($i=1,\ldots,N$) has a band amplitude $f_i(\pbf)$ and a momentum-independent spinor $\eta^i$ fixing its moment $\hat{\mathbf n}_i$:
\begin{equation}
\ket{\phi_i}=\sum_{\pbf s}\eta^i_s f_i(\pbf)\,\hat c^\dagger_{\pbf s}\ket{0},\qquad\hat{\mathbf n}_i=\eta^{i\dagger}\boldsymbol\sigma\eta^i,
\label{eq:em-orbital}
\end{equation}
with $\hat c^\dagger_{\pbf s}$ creating an electron of spin $s$ in the lower band at momentum $\pbf$. Let every amplitude be real in real space, $f_i(-\pbf)^*=f_i(\pbf)$, as in the crystals at $\lambda=0$, which the $z$-AFM approaches at small $\lambda$. Turning the moments with the amplitudes fixed then leaves the one-body and Hartree energies unchanged, because both bands have the dispersion $p^2/r_s^2$ and the density of each orbital does not depend on its moment. The Fock energy per electron is $-\frac{1}{2N}\sum_{i,j}K_{ij}$ up to a constant. For a pair of equal or opposite moments,
\begin{equation}
K_{ij}=\begin{cases}
(n^z_i)^2K^B_{ij}+\text{const.},&\hat{\mathbf n}_j=\hat{\mathbf n}_i,\\
\big[1-(n^z_i)^2\big]K^B_{ij},&\hat{\mathbf n}_j=-\hat{\mathbf n}_i,
\end{cases}
\label{eq:em-exchange-moments}
\end{equation}
where the constant does not depend on the direction of the moments. The exchange $K^B_{ij}\ge0$ depends on the amplitudes $f_i$ and $f_j$ but not on the moments, and it is the part of the Fock energy that carries the Berry connection of the band~\cite[Sec.~\ref{sm:berry-anisotropy}]{SM}.

The $K^B_{ij}$ term is an exchange anisotropy. For opposite moments it vanishes along $z$ and is largest in the plane. Turning all moments from $z$ into the plane while keeping the orbital amplitudes fixed changes the energy per electron from $\mathcal E_z$ to $\mathcal E_\parallel$, by
\begin{equation}
\Delta E_{\mathrm{turn}}\equiv \mathcal E_\parallel-\mathcal E_z=\frac1N\sum_{i<j}n^z_in^z_j\,K^B_{ij}.
\label{eq:em-turn}
\end{equation}
For small $\lambda$, $K^B_{ij}\propto\lambda^4$, because the spin-dependent overlap density it is built from is proportional to the Berry curvature $2\lambda^2$ of the spin-up band at zero momentum~\cite[Sec.~\ref{sm:berry-anisotropy}]{SM}.

\begin{figure}[!tbp]
\centering
\includegraphics[width=0.92\linewidth]{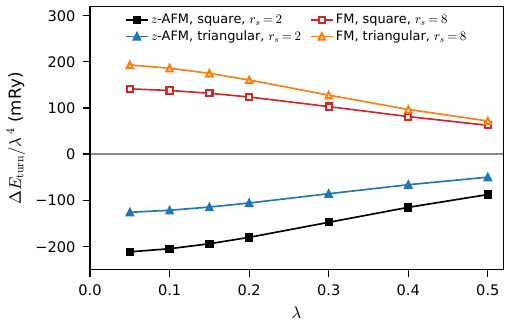}
\caption{\textbf{Turn of the moments into the plane.} The energy change per electron $\Delta E_{\mathrm{turn}}$ of Eq.~\eqref{eq:em-turn}, divided by $\lambda^4$, for two $z$-AFMs at $r_s=2$ and two ferromagnets (FMs) at $r_s=8$. Each crystal is converged at $\lambda=0$, and its orbitals are held fixed while the energy is evaluated at each $\lambda$. A negative value means that the turn lowers the energy.}
\label{fig:em-turn}
\end{figure}

The turn of Eq.~\eqref{eq:em-turn} raises the energy of a ferromagnet, where every $n^z_in^z_j=1$, and lowers that of an antiferromagnet when the pairs of opposite moments dominate, as for nearest neighbors, whose orbitals overlap most. Converged at $\lambda=0$ and evaluated at $\lambda>0$ with their orbitals held fixed, the $z$-AFM and the ferromagnet on the square and the triangular $\nu=2$ unit cells follow the $\lambda^4$ law with these signs (Fig.~\ref{fig:em-turn}).

\emph{The zone edge determines the spin composition.}---The difference in Fock energy between the two spin-textured WCs comes mostly from crystal momenta near the zone corners and edge midpoints of the triangular $\nu=2$ unit cell~\cite[Sec.~\ref{sm:zone-edge}]{SM}. Motivated by this observation, we construct a zone-edge model to describe the spin composition of the two WCs. The model extends the patch models of Refs.~\cite{Soejima2024,Dong2024} by including the edge midpoints and retains the Slater determinants of $\nu=2$ electrons per unit cell built from the lower-band plane waves of both spins at the crystal momenta $\{\Gamma,\Kbf,\Kbf',\Mbf_1,\Mbf_2,\Mbf_3\}$ of the zone center, the zone corners and the edge midpoints. A $g_{m,6}$ determinant, $m=2$ or $-6$, invariant under $g_{m,6}$ and $\mathcal P\Top$, fills at the corner $\Kbf$ the orbital
\begin{equation}
\ket{\psi_K}=\cos\tfrac{\vartheta_K}{2}\ket{\tilde\Kbf_l,\up}+e^{i\chi_K}\sin\tfrac{\vartheta_K}{2}\ket{\tilde\Kbf_{l-6/m},\dw}
\label{eq:em-mixing}
\end{equation}
and its $\mathcal P\Top$ partner. Here $\ket{\tilde\Kbf_l,s}$ is the superposition of the spin-$s$ plane waves at the three corners equivalent to $\Kbf$ that has the eigenvalue $e^{2\pi il/3}$ under $\mathcal R_{2\pi/3}$ about $\rbf_0$, and $l$ is fixed by symmetry~\cite[Sec.~\ref{sm:zone-edge}]{SM}.

\begin{figure}[!tbp]
\centering
\includegraphics[width=0.92\linewidth]{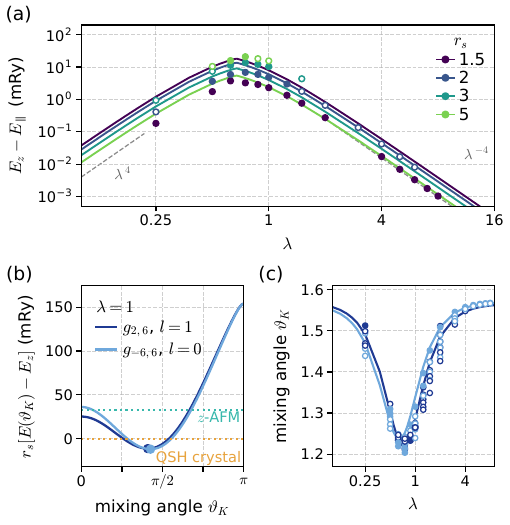}
\caption{\textbf{Zone-edge model on the triangular $\nu=2$ unit cell.} (a) $E_z-E_\parallel$ from Hartree--Fock (dots) and the model (lines), with dashed guides $\lambda^4$ and $\lambda^{-4}$; values below their error are omitted. (b) Interaction energy of the $g_{2,6}$ and $g_{-6,6}$ determinants at $\lambda=1$ against $\vartheta_K$ of Eq.~\eqref{eq:em-mixing}, measured from the QSH crystal, with the $z$-AFM dotted. (c) $\vartheta_K$ of the $g_{2,6}$ and $g_{-6,6}$ minima (lines) and of the Hartree--Fock WCs at $r_s\le5$ (markers). Filled markers in (a) and (c): ground states of Fig.~\ref{fig:phase-diagram}.}
\label{fig:em-zone-edge}
\end{figure}

The angle $\vartheta_K$ sets the spin-up amplitude $\cos(\vartheta_K/2)$ of $\ket{\psi_K}$, from a moment along $z$ at $\vartheta_K=0$ to spin-up and spin-down amplitudes of equal magnitude at $\vartheta_K=\pi/2$. The out-of-plane spin density $s_z(\rbf)$ of the $g_{2,6}$ and $g_{-6,6}$ determinants still vanishes at every $\vartheta_K$, as in the Hartree--Fock WCs, by their symmetry $U_z(\pi)\Top$~\cite[Sec.~\ref{sm:spin-textured}]{SM}. Minimizing the energy over the angles and phases, including a second angle at the edge midpoints, gives the $g_{2,6}$ and $g_{-6,6}$ minima [Fig.~\ref{fig:em-zone-edge}(b)]. The Hartree--Fock WCs, projected onto the model orbitals, differ in $\vartheta_K$ from these minima by a median of $0.01$~rad at the triangular spin-textured ground states [Fig.~\ref{fig:em-zone-edge}(c)].

In the model, $\vartheta_K\to\pi/2$ at small and large $\lambda$, as for collinear moments turned into the plane, and $E_z-E_\parallel$ follows the Hartree--Fock one [Fig.~\ref{fig:em-zone-edge}(a)]. The model does not resolve which of the two WCs is lower, since it lacks their kinetic-energy difference~\cite[Sec.~\ref{sm:zone-edge}]{SM}.

\StartSupplement
\addtocontents{toc}{\string\KeepContents}

\title{Supplemental Material:\\ \texorpdfstring{$\mathcal{PT}$}{PT}-symmetric Spin Textured Wigner Crystals}

\author{Huu-Thong Le}
\affiliation{Department of Physics, The Pennsylvania State University, University Park, Pennsylvania 16802, USA}

\author{Mu-Yang Chen}
\affiliation{Department of Physics, The Pennsylvania State University, University Park, Pennsylvania 16802, USA}

\author{Wangqian Miao}
\affiliation{Department of Physics, The Pennsylvania State University, University Park, Pennsylvania 16802, USA}
\affiliation{Center for Theory of Emergent Quantum Matter,
The Pennsylvania State University, University Park, Pennsylvania 16802, USA}

\author{Chaoxing Liu}
\email{cxl56@psu.edu}
\affiliation{Department of Physics, The Pennsylvania State University, University Park, Pennsylvania 16802, USA}
\affiliation{Center for Theory of Emergent Quantum Matter, The Pennsylvania State University, University Park, Pennsylvania 16802, USA}

\date{December 30, 2026}

\maketitle

\SkipContents
\tableofcontents

\renewcommand{\theequation}{S\arabic{equation}}

\appendix
\renewcommand{\appendixname}{Supplemental Material}
\makeatletter
\c@secnumdepth=4
\makeatother
\setcounter{section}{0}
\renewcommand{\thesection}{\Alph{section}}
\setcounter{figure}{0}
\renewcommand{\thefigure}{S\arabic{figure}}
\setcounter{table}{0}
\renewcommand{\thetable}{S\arabic{table}}
\makeatletter
\@removefromreset{equation}{section}
\makeatother
\renewcommand{\theequation}{S\arabic{equation}}

\section{Time-reversal-invariant spinful \texorpdfstring{$\lambda$}{lambda}-jellium model and spin-spatial symmetry}
\label{sm:model-symmetry}

In this section, we describe the spinful $\lambda$-jellium model of Eq.~\eqref{eq:model-hamiltonian} of the main text and its symmetries.

\emph{Model Hamiltonian.}---We use the basis $(\ket{\up,1},\ket{\up,2},\ket{\dw,1},\ket{\dw,2})$ and denote spin up $(\up)$ and spin down $(\dw)$ along $z$ by $s=+1$ and $-1$, respectively. We choose orbital 1 to have $s$-like character and orbital 2 to have $(p_x-is p_y)$-like character, with orbital angular momenta $0$ and $-s$ along $z$, respectively ($\hbar=1$). In this basis, the single-particle part at momentum $\qbf=(q_x,q_y)$ is
\begin{eqnarray}
   h_{\mathrm{TR}}(\qbf)=\begin{pmatrix}
 h_+(\qbf) & 0\\[6pt]
 0 & h_-(\qbf)
 \end{pmatrix},
 \label{eq:sm-htr}
\end{eqnarray}
with the orbital blocks
\begin{equation}
 h_s(\qbf)=
 \begin{pmatrix}
 \dfrac{q^2}{r_s^2}+\Delta\lambda^2q^2 & -\Delta\lambda(s q_x-iq_y)\\[6pt]
 -\Delta\lambda(s q_x+iq_y) & \dfrac{q^2}{r_s^2}+\Delta
 \end{pmatrix},
 \label{eq:sm-block}
\end{equation}
where $q=|\qbf|$. Each block has the eigenvalues $\epsilon_-(\qbf)=q^2/r_s^2$ and $\epsilon_+(\qbf)=q^2/r_s^2+\Delta(1+\lambda^2q^2)$. In the limit $\Delta\to\infty$ taken throughout, only the lower band of each spin is kept. The lower-band dispersion does not depend on $\lambda$, which enters only through the normalized orbital spinors
\begin{equation}
 \zeta^s_{\qbf}=\frac{1}{\sqrt{1+\lambda^2q^2}}
 \begin{pmatrix}1\\ s\lambda q_s\end{pmatrix},
 \qquad q_s=q_x+isq_y.
 \label{eq:sm-hf-spinor}
\end{equation}

\emph{Time-reversal and inversion symmetries.}---Time reversal $\Top=i\sigma_yK$, with $K$ complex conjugation, is a symmetry because $h_-(\qbf)=h_+^*(-\qbf)$. Spatial inversion acts on a four-component wave function as $(\mathcal P\Psi)(\rbf)=\tau_z\Psi(-\rbf)$ and is a symmetry because $\tau_z h_s(\qbf)\tau_z=h_s(-\qbf)$. Since both $\mathcal P$ and $\Top$ reverse momentum, their combined operation leaves every momentum invariant. Furthermore, $\mathcal P$ commutes with $\Top$ and $\mathcal P^2=1$, so that on a single electron
\begin{equation}
 (\mathcal P\Top)^2=-1.
 \label{eq:sm-pt}
\end{equation}
Equation~\eqref{eq:sm-pt} enforces Kramers degeneracy at every momentum~\cite{SM-Kramers1930,SM-Wigner1932}. This degeneracy persists in magnetically ordered states that break $\mathcal P$ and $\Top$ individually but preserve their product $\mathcal P\Top$.

\emph{Spin-spatial symmetry group.}---Despite the intrinsic spin--orbit coupling in Eq.~\eqref{eq:sm-block}, the Hamiltonian conserves the total spin projection $S_z$ and is invariant under continuous spin rotations about the $z$ axis through an arbitrary angle $\beta$, represented on a single electron by
\begin{equation}
 U_z(\beta)=e^{-i\beta\sigma_z/2}.
 \label{eq:sm-spin-rotation}
\end{equation}
Independently, the Hamiltonian preserves continuous translations and spatial rotations in the two-dimensional plane.

Let $R_\theta$ denote the counterclockwise rotation of the plane through angle $\theta$, which acts on the column vector $\rbf=(x,y)^T$ as the matrix
\begin{equation}
 R_\theta=\begin{pmatrix}\cos\theta&-\sin\theta\\ \sin\theta&\cos\theta\end{pmatrix}.
 \label{eq:sm-rotation-matrix}
\end{equation}
Since the two orbital components carry angular momenta $0$ and $-s$ along $z$, respectively, a spatial rotation by an angle $\theta$ multiplies them by $1$ and $e^{is\theta}$. Accordingly, a spatial rotation $\mathcal R_\theta$ about the origin acts on the two-component orbital wave function $\Psi_s$ in spin sector $s$ as
\begin{equation}
 (\mathcal R_\theta\Psi)_s(\rbf)=D^s_\theta\Psi_s(R_\theta^{-1}\rbf),
 \qquad D^s_\theta=\begin{pmatrix}1&0\\0&e^{is\theta}\end{pmatrix}.
 \label{eq:sm-space-rotation}
\end{equation}
The orbital transformation obeys $D^s_\theta h_s(\qbf)D^{s\dagger}_\theta=h_s(R_\theta\qbf)$ and maps the lower-band spinor as $D^s_\theta\zeta^s_{\qbf}=\zeta^s_{R_\theta\qbf}$. For $\theta=\pi$, $D^s_\pi=\tau_z$ recovers inversion $\mathcal P=\mathcal R_\pi$.

The reflection $\mathcal M_y$ about the $x$ axis acts as
\begin{equation}
 (\mathcal M_y\Psi)(x,y)=\sigma_x\tau_z\Psi(x,-y).
 \label{eq:sm-reflection}
\end{equation}
While translations and spatial rotations commute with $U_z(\beta)$, reflection reverses the spin rotation angle,
\begin{equation}
 \mathcal M_y U_z(\beta)\mathcal M_y^{-1}=U_z(-\beta).
 \label{eq:sm-reflection-spin}
\end{equation}
The Coulomb interaction and uniform neutralizing background preserve all these symmetries. Consequently, apart from time reversal $\Top$ and global charge rotations $U(1)_c$, the spin-spatial symmetry group for $\lambda\neq 0$ is
\begin{equation}
 \mathcal G_H=U(1)_{S_z}\rtimes E(2),\qquad E(2)=\mathbb R^2\rtimes O(2),
 \label{eq:sm-spin-space-group}
\end{equation}
where $E(2)$ is the planar Euclidean group of translations, rotations, and reflections. The semidirect product follows from Eq.~\eqref{eq:sm-reflection-spin}. At $\lambda=0$, the spin symmetry is enhanced to $SU(2)$.

\emph{Combined spin and spatial rotations.}---The independent spin and spatial rotations in Eq.~\eqref{eq:sm-spin-space-group} allow us to characterize magnetically ordered states using the notation from the spin-space group~\cite{SM-Brinkman1966,SM-Xiao2024SSG,SM-Chen2024SSG,SM-Jiang2024SSG}. We denote a combined spin rotation through $2\pi/m$ and spatial rotation through $2\pi/n$ about $\rbf_0$ by
\begin{equation}
 g_{m,n}\equiv U_z(2\pi/m)\,\mathcal R_{2\pi/n}(\rbf_0).
 \label{eq:sm-combined}
\end{equation}
The three spin-textured Wigner crystal (WC) phases discussed in the main text are characterized by the combined rotations
\begin{equation}
 \begin{aligned}
 g_{2,6}&=U_z(\pi)\mathcal R_{\pi/3}(\rbf_0),\\
 g_{-6,6}&=U_z(-\pi/3)\mathcal R_{\pi/3}(\rbf_0),\\
 g_{2,4}&=U_z(\pi)\mathcal R_{\pi/2}(\rbf_0).
 \end{aligned}
 \label{eq:sm-wc-rotations}
\end{equation}
The rotation center $\rbf_0$ depends on the WC phase and is specified for each case in Sec.~\ref{sm:spin-textured}.

\section{Self-consistent Hartree--Fock calculations}
\label{sm:numerics}

We solve the Hartree--Fock (HF) equations of Eq.~\eqref{eq:model-hamiltonian} of the main text in the projected lower bands. After projection onto the lower bands, we retain both spin projections and allow each occupied Hartree--Fock orbital to be a coherent superposition of spin-up and spin-down states.

\emph{Projected plane-wave basis.}---We use the lower-band dispersion $\epsilon_{\pbf}\equiv\epsilon_-(\pbf)$ and the spinors $\zeta^{s=\pm}_{\pbf}$ of Eq.~\eqref{eq:sm-hf-spinor}. As in the main text, lengths are measured in units of $a=(\pi n_e)^{-1/2}$, where $n_e$ is the electron density, so each electron occupies an area $\pi$ and a unit cell containing $\nu$ electrons has area $\pi\nu$. We impose periodic boundary conditions on $N_{k_1}\times N_{k_1}$ unit cells, giving $N=\nu N_{k_1}^2$ electrons in area $\mathcal A=\pi N$. Periodic boundary conditions then allow $N_{k_1}$ crystal momenta along each primitive reciprocal lattice vector, so the mesh holds the $N_{k_1}^2$ inequivalent crystal momenta in the first Brillouin zone (BZ), $\kbf=(n_1\bbf_1+n_2\bbf_2)/N_{k_1}$ with integers $n_1,n_2$, where $\bbf_1$ and $\bbf_2$ are the primitive reciprocal lattice vectors of the crystal. At each $\kbf$, we retain $N_{\mathrm{orb}}$ reciprocal-lattice vectors $\Gbf_m$ per spin. For $m=1,\ldots,N_{\mathrm{orb}}$, the basis function at position $\rbf$ is
\begin{equation}
 \phi_{\kbf ms}(\rbf)=
 \frac{e^{i(\kbf+\Gbf_m)\cdot\rbf}}{\sqrt{\mathcal A}}\,
 \ket{s}\otimes\zeta^{s}_{\kbf+\Gbf_m},
 \label{eq:sm-basis}
\end{equation}
where $\ket{s}$ is the physical spin state. The operator $c_{\kbf ms}$ annihilates an electron in the basis state $\phi_{\kbf ms}$, and $c_{\kbf}$ is the column of the $2N_{\mathrm{orb}}$ operators $c_{\kbf ms}$.

\emph{Hartree--Fock energy and fields.}---The two-dimensional Fourier transform of the Coulomb interaction is
\begin{equation}
 V(\qbf)=V(q)=\frac{4\pi}{r_s q},\qquad q=|\qbf|\ne 0.
 \label{eq:sm-coulomb-transfer}
\end{equation}
In the basis of Eq.~\eqref{eq:sm-basis}, the Hamiltonian of Eq.~\eqref{eq:model-hamiltonian} of the main text with its neutralizing background is
\begin{equation}
 \hat H=\sum_{\kbf}^{\mathrm{BZ}}c^\dg_{\kbf}h_0(\kbf)c_{\kbf}
 +\frac{1}{2\mathcal A}\sum_{\qbf\ne\mathbf 0}V(\qbf)\,{:}\hat n(\qbf)\hat n(-\qbf){:}
 +N\xi_{\mathrm M},
 \label{eq:sm-hamiltonian}
\end{equation}
where $\sum_{\kbf}^{\mathrm{BZ}}$ runs over the $N_{k_1}^2$ crystal momenta of the mesh in the first BZ, the sum over $\qbf\ne\mathbf 0$ runs over all momentum transfers between basis states, including those outside the first BZ, $h_0(\kbf)$ is diagonal with entries $\epsilon_{\kbf+\Gbf_m}$ for either spin, ${:}\cdots{:}$ denotes normal ordering, and $\hat n(\qbf)=\int\mathrm d^2r\,e^{-i\qbf\cdot\rbf}\,\hat n(\rbf)$ is the Fourier component of the electron density $\hat n(\rbf)$. The background cancels the $\qbf=\mathbf 0$ term of the interaction in a neutral cell and leaves the constant $N\xi_{\mathrm M}$, where the Madelung energy per electron $\xi_{\mathrm M}$ is the energy of one electron with its own periodic images and with its own share of the background. Ewald summation~\cite{SM-Ewald1921,SM-Parry1975} gives $\xi_{\mathrm M}=\mathcal M/(r_s\sqrt{\mathcal A})$, with $\mathcal M=-3.9210315786$ for the triangular and $-3.9002649200$ for the square simulation cell.

In the basis of Eq.~\eqref{eq:sm-basis}, the density component is
\begin{equation}
 \hat n(\qbf)=\sum_{\kbf}^{\mathrm{BZ}}c^\dg_{\kbf}\Lambda(\qbf,\kbf)c_{[\kbf+\qbf]},
 \label{eq:sm-density-operator}
\end{equation}
where $[\kbf+\qbf]$ is the momentum in the first BZ equivalent to $\kbf+\qbf$, and $\Lambda=\mathrm{diag}(\Lambda_\up,\Lambda_\dw)$ has the blocks, with $\kbf'=[\kbf+\qbf]$,
\begin{equation}
 [\Lambda_{s}(\qbf,\kbf)]_{mn}=
 \bra{\phi_{\kbf ms}}e^{-i\qbf\cdot\rbf}\ket{\phi_{\kbf'ns}}=
 (\zeta^{s}_{\kbf+\Gbf_m})^\dg\zeta^{s}_{\kbf'+\Gbf_n}
 \,\delta_{\kbf+\Gbf_m+\qbf,\,\kbf'+\Gbf_n},
 \label{eq:sm-hf-vertex}
\end{equation}
where $n$ has the same range as $m$ and $\delta$ is the Kronecker delta function.

An HF state that is periodic with the chosen unit cell conserves crystal momentum, so its one-body density matrix is diagonal in $\kbf$,
\begin{equation}
 [\rho^{ss'}(\kbf,\kbf')]_{mn}
 \equiv\expect{c^\dg_{\kbf' ns'}c_{\kbf ms}}
 =\delta_{\kbf\kbf'}[\rho^{ss'}(\kbf)]_{mn},
 \qquad \sum_{\kbf}^{\mathrm{BZ}}\mathrm{Tr}\,\rho(\kbf)=N,
 \label{eq:sm-hf-rho}
\end{equation}
where $s,s'=\up,\dw$ and $m,n=1,\ldots,N_{\mathrm{orb}}$ index the basis states of Eq.~\eqref{eq:sm-basis}, and $\mathrm{Tr}$ is the trace over both indices.

The energy of a Slater determinant $\ket{\Phi}$ is $E_{\mathrm{HF}}[\rho]=\bra{\Phi}\hat H\ket{\Phi}$. Wick's theorem expresses it through the density matrix of Eq.~\eqref{eq:sm-hf-rho}. The direct contraction of ${:}\hat n(\qbf)\hat n(-\qbf){:}$ is nonzero only at $\qbf=\Gbf$, where it gives $|n(\Gbf)|^2$ with $n(\Gbf)=\expect{\hat n(\Gbf)}$. The exchange contraction gives a trace over the mesh. The energy per electron, by which we compare states at different fillings, is the sum of the kinetic, Hartree and Fock energies,
\begin{align}
 \frac{E_{\mathrm{HF}}[\rho]}{N}
 &{}=E_{\mathrm{kin}}+E_{\mathrm H}+E_{\mathrm F},
 \label{eq:sm-energy-parts}\\
 E_{\mathrm{kin}}
 &{}=\frac1N\sum_{\kbf}^{\mathrm{BZ}}\mathrm{Tr}[h_0(\kbf)\rho(\kbf)],
 \label{eq:sm-kinetic-energy}\\
 E_{\mathrm H}
 &{}=\frac{1}{2N\mathcal A}\sum_{\Gbf\ne\mathbf 0}V(\Gbf)\,|n(\Gbf)|^2,
 \label{eq:sm-hartree-energy}\\
 E_{\mathrm F}
 &{}=-\frac{1}{2N\mathcal A}\sum_{\kbf}^{\mathrm{BZ}}\sum_{\qbf\ne\mathbf 0}V(\qbf)\,
 \mathrm{Tr}\!\left[\rho(\kbf)\Lambda(\qbf,\kbf)\rho([\kbf+\qbf])\Lambda^\dg(\qbf,\kbf)\right]
 +\xi_{\mathrm M},
 \label{eq:sm-exchange-trace}
\end{align}
The Hartree energy is the electrostatic energy of the density wave $n(\Gbf)=\sum_{\kbf}^{\mathrm{BZ}}\mathrm{Tr}[\Lambda(\Gbf,\kbf)\rho(\kbf)]$, the Fourier amplitude of the electron density.

The HF Hamiltonian is the derivative of the energy with respect to the density matrix. Writing $i=(m,s)$ and $j=(n,s')$ for the indices of $\rho(\kbf)$ in Eq.~\eqref{eq:sm-hf-rho}, we define $[h_{\mathrm{HF}}(\kbf)]_{ij}\equiv\partial E_{\mathrm{HF}}/\partial[\rho(\kbf)]_{ji}$, with every other element held fixed, so that
\begin{equation}
 h_{\mathrm{HF}}=h_0+\Sigma_{\mathrm H}+\Sigma_{\mathrm F}.
 \label{eq:sm-hf-hamiltonian}
\end{equation}
The Hartree and Fock fields are
\begin{align}
 [\Sigma_{\mathrm H}(\kbf)]_{ij}
 &{}\equiv N\frac{\partial E_{\mathrm H}}{\partial[\rho(\kbf)]_{ji}}
 =\frac{1}{\mathcal A}\sum_{\Gbf\ne\mathbf 0}
 V(\Gbf)n(\Gbf)^*\,[\Lambda(\Gbf,\kbf)]_{ij},
 \label{eq:sm-hf-hartree}\\
 [\Sigma_{\mathrm F}(\kbf)]_{ij}
 &{}\equiv N\frac{\partial E_{\mathrm F}}{\partial[\rho(\kbf)]_{ji}}
 =-\frac{1}{\mathcal A}\sum_{\qbf\ne\mathbf 0}
 V(\qbf)[\Lambda(\qbf,\kbf)\rho([\kbf+\qbf])\Lambda^\dg(\qbf,\kbf)]_{ij}.
 \label{eq:sm-hf-fock}
\end{align}
In terms of the Hartree and Fock fields, the energy is
\begin{equation}
 E_{\mathrm{HF}}=\sum_{\kbf}^{\mathrm{BZ}}\mathrm{Tr}\!\left\{
 \left[h_0(\kbf)+\half\Sigma_{\mathrm H}(\kbf)+\half\Sigma_{\mathrm F}(\kbf)\right]\rho(\kbf)\right\}{}+N\xi_{\mathrm M}.
 \label{eq:sm-energy}
\end{equation}

\emph{Self-consistency.}---At iteration $l$, we diagonalize $h_{\mathrm{HF}}^{(l)}$, built from the input density matrix $\rho^{(l)}$, at each $\kbf$ and fill the $N$ lowest eigenstates of the whole mesh, so that the number of occupied states may vary with $\kbf$ in a metal. With normalized eigenvectors $\ket{u_{j\kbf}}$ and occupations $f_{j\kbf}\in\{0,1\}$, the output density matrix at zero temperature is
\begin{equation}
 \rho_{\mathrm{out}}^{(l)}(\kbf)=
 \sum_{j=1}^{2N_{\mathrm{orb}}} f_{j\kbf}
 \ket{u_{j\kbf}}\bra{u_{j\kbf}}.
 \label{eq:sm-hf-update}
\end{equation}
A run has converged when, at the same iteration, $\max_{\kbf}\|\rho_{\mathrm{out}}^{(l)}(\kbf)-\rho^{(l)}(\kbf)\|_{\mathrm F}<10^{-8}$, $\max_{\kbf}\|[h_{\mathrm{HF}}^{(l)}(\kbf),\rho^{(l)}(\kbf)]\|_{\mathrm F}<10^{-8}$~Ry, and Eq.~\eqref{eq:sm-energy} at the input density changes by less than $10^{-10}$~Ry, with $\|X\|_{\mathrm F}=(\mathrm{Tr}\,X^\dg X)^{1/2}$ the Frobenius norm.

\section{Numerical details}
\label{sm:atlas}

In this section, we describe the numerical procedures used to determine the HF phase diagram and assess the convergence and stability of the resulting states.

\emph{Unit cells, seeds, and meshes.}---We compare triangular and square unit cells with $\nu=1$ and $2$ against a uniform liquid whose spin polarization minimizes its energy. For $r_s>1.5$ and $0<\lambda<4$, we also tested triangular unit cells with $\nu=3$ and $4$ and the square unit cell with $\nu=4$. These unit cells give a lower state at only 5 of the 70 such points, four of which lie on boundaries between phases, and leaving them out changes the color of no point in Fig.~\ref{fig:phase-diagram} of the main text. We therefore do not report them in this work. A density matrix that is diagonal in spin stays diagonal during the HF iteration. In the HF Hamiltonian $h_{\mathrm{HF}}$ [Eq.~\eqref{eq:sm-hf-hamiltonian}], the kinetic term $h_0$ and the Hartree field $\Sigma_{\mathrm H}$ do not mix spins, and the spin-off-diagonal block of $\Sigma_{\mathrm F}$ in Eq.~\eqref{eq:sm-hf-fock} is linear in $\rho^{\up\dw}$ and thus vanishes when $\rho^{\up\dw}=0$. The states with in-plane spin order are therefore reached only from seeds with $\rho^{\up\dw}\neq0$: noncollinear seeds, collinear solutions perturbed by spin mixing, and random seeds.

For each unit cell, we fill shells of reciprocal-lattice vectors $\Gbf_m$ of equal length $|\Gbf_m|$, shortest first, until the basis holds at least $19\nu$ plane waves per spin. Raising this minimum from $19\nu$ to $37\nu$ changes the energy of a crystal ground state by less than $10^{-6}$~Ry per electron and leaves the phase diagram unchanged. The change of the ground state's energy in this test is added to the error bar of each energy difference between it and a competing crystal.

We first run the HF calculation with different seeds on the smallest mesh of each unit cell. These meshes are $N_{k_1}\times N_{k_1}$ with $N_{k_1}=12$ for $\nu=1$, $N_{k_1}=9$ for the triangular and $8$ for the square unit cell at $\nu=2$, $N_{k_1}=7$ for $\nu=3$, and $N_{k_1}=6$ for $\nu=4$, and hold $N=\nu N_{k_1}^2=128$ to $162$ electrons. The lowest state of each phase is then rebuilt on two or more larger meshes in turn. Each run starts either from its converged state on the preceding, smaller mesh or from its seed.

The energy per electron on the three largest of these meshes is extrapolated to $N_{k_1}\to\infty$ with
\begin{equation}
 \bar\epsilon(N_{k_1})=\bar\epsilon_\infty+AN_{k_1}^{-\alpha},
 \label{eq:sm-extrapolation}
\end{equation}
which has three fitting parameters: the extrapolated energy per electron $\bar\epsilon_\infty$, the amplitude $A$ and the exponent $\alpha$ of the finite-size correction. For most crystal ground states of Fig.~\ref{fig:phase-diagram} of the main text, the fitted $\alpha$ lies between $2.9$ and $3.1$. If the energies on the three meshes change monotonically with $N_{k_1}$, we fit all three parameters and keep the fitted $\alpha$ if it lies between $1.5$ and $4$. Otherwise we fix $\alpha=3$ and fit $\bar\epsilon_\infty$ and $A$ by least squares. We estimate the error of $\bar\epsilon_\infty$ by repeating the fit with $\alpha=2$, $\alpha=3$ and the fitted $\alpha$ and taking the largest change of $\bar\epsilon_\infty$. To this we add the largest distance between the energies on the three meshes and the fitted curve, which measures how well the power law describes them. To estimate accurately the energy difference between crystals that are close in energy and share a unit cell, we also extrapolate their energy difference on their common meshes, which cancels most of the finite-size error.

\begin{figure}[tbp]
\centering
\includegraphics{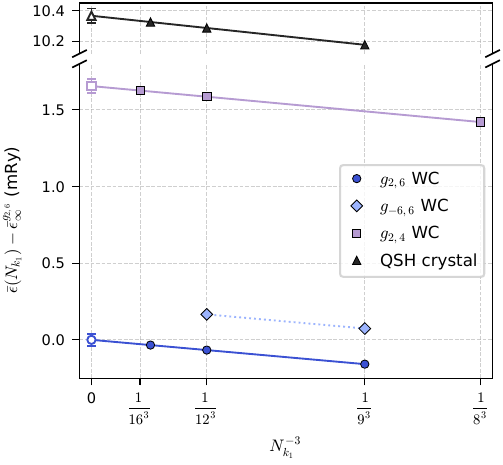}
\caption{\textbf{Mesh extrapolation of the crystals of Table~\ref{tab:three-states} of the main text at $(r_s,\lambda)=(3,1)$.} Filled markers: energy per electron $\bar\epsilon(N_{k_1})$ on the $N_{k_1}\times N_{k_1}$ mesh, relative to the extrapolated energy $\bar\epsilon_\infty$ of the $g_{2,6}$ WC. Solid lines: fits of Eq.~\eqref{eq:sm-extrapolation}. Open markers: $\bar\epsilon_\infty$ with its error bar. The $g_{2,6}$ WC and the $g_{2,4}$ WC are local minima of the HF energy, and the $g_{-6,6}$ WC and the QSH crystal are saddle points. On the $12\times12$ mesh, a spin-flip seed built from the QSH crystal converges to the $g_{-6,6}$ WC. On the $15\times15$ mesh, the same seed converges to the $g_{2,6}$ WC.}
\label{fig:sm-extrapolation}
\end{figure}

Figure~\ref{fig:sm-extrapolation} shows these extrapolations at the representative $(r_s,\lambda)=(3,1)$ for the four crystals of Table~\ref{tab:three-states} of the main text. The energies in that table are those of the $12\times12$ mesh. Extrapolated on common meshes, the energy of the QSH crystal lies $10.367\pm0.008$~mRy per electron above that of the $g_{2,6}$ WC, compared with $10.35$~mRy on the $12\times12$ mesh. The $g_{2,4}$ WC, on the square unit cell, lies $1.65\pm0.06$~mRy per electron above the $g_{2,6}$ WC.

\emph{Stability.}---\paragraphlabel{sm:stability}To test whether a self-consistent state is a local minimum of Eq.~\eqref{eq:sm-energy}, we consider every small rotation of its density matrix at each $\kbf$,
\begin{equation}
 \rho(\kbf)\to e^{i\kappa(\kbf)}\rho(\kbf)e^{-i\kappa(\kbf)},
 \label{eq:sm-orbital-rotation}
\end{equation}
where $\kappa(\kbf)$ is an arbitrary small Hermitian matrix. Only its elements $\kappa_{aj}(\kbf)=\bra{u_{a\kbf}}\kappa(\kbf)\ket{u_{j\kbf}}$ between an empty state $a$ and an occupied state $j$ of Eq.~\eqref{eq:sm-hf-update} change $\rho(\kbf)$. We collect $t_{aj}(\kbf)=i\kappa_{aj}(\kbf)$ in a vector $t$ and write $x=(t,t^*)$. The energy of Eq.~\eqref{eq:sm-energy} then becomes
\begin{equation}
 E_{\mathrm{HF}}(x)=E_{\mathrm{HF}}(0)+\half x^\dg E^{(2)}x+O(x^3),\qquad
 E^{(2)}=\begin{pmatrix}\mathsf A & \mathsf B\\ \mathsf B^* & \mathsf A^*\end{pmatrix},
 \label{eq:sm-orbital-hessian}
\end{equation}
with no linear term, because a self-consistent state is stationary~\cite{SM-Thouless1960,SM-SeegerPople1977}. The Hermitian matrix $E^{(2)}$ is the stability matrix~\cite{SM-SeegerPople1977}, with the blocks
\begin{align}
 \mathsf A_{aj\kbf,\,bi\kbf'}&{}=\left(\varepsilon_{a\kbf}-\varepsilon_{j\kbf}\right)\delta_{ab}\delta_{ji}\delta_{\kbf\kbf'}+\langle a\kbf,i\kbf'|V|j\kbf,b\kbf'\rangle-\langle a\kbf,i\kbf'|V|b\kbf',j\kbf\rangle,\nonumber\\
 \mathsf B_{aj\kbf,\,bi\kbf'}&{}=\langle a\kbf,b\kbf'|V|j\kbf,i\kbf'\rangle-\langle a\kbf,b\kbf'|V|i\kbf',j\kbf\rangle.
 \label{eq:sm-stability-blocks}
\end{align}
Here $\varepsilon_{j\kbf}$ is the eigenvalue of $h_{\mathrm{HF}}(\kbf)$ for $\ket{u_{j\kbf}}$, $a,b$ run over the empty states and $i,j$ over the occupied states, and $\langle pq|V|rs\rangle$ is the matrix element of the interaction term of Eq.~\eqref{eq:sm-hamiltonian} in which one electron scatters from state $r$ to state $p$ and the other from $s$ to $q$.
The state is a local minimum only if $E^{(2)}$ has no negative eigenvalue. Its lowest eigenvalue is the smallest second-order energy change per unit $\sum_{\kbf,a,j}|t_{aj}(\kbf)|^2$, and its eigenvector is the most unstable rotation. Each spontaneously broken continuous symmetry generates a zero-energy mode. The relevant continuous symmetries are spatial translations, spin rotations about the $z$ axis and, at $\lambda=0$, spin rotations about every axis. We exclude these zero modes from the stability analysis. We call a state unstable when the lowest eigenvalue lies below $-10^{-6}$~Ry.

Every crystal ground state of Fig.~\ref{fig:phase-diagram} of the main text passes this test, with spin-conserving and spin-flip rotations, within its unit cell. The quantum spin Hall (QSH) crystal, collinear along $z$ with Chern numbers $C_\up=-C_\dw=1$, has a negative eigenvalue of $E^{(2)}$ for spin-flip rotations in every test. Of the four crystals in Table~\ref{tab:three-states} of the main text, the $g_{2,6}$ WC and the $g_{2,4}$ WC are local minima, and the $g_{-6,6}$ WC and the QSH crystal are saddle points. Following the unstable mode of the $g_{-6,6}$ WC leads to the $g_{2,6}$ WC.

\emph{Benchmark at $\lambda=0$.}---At $\lambda=0$, the model reduces to the two-dimensional electron gas. For its uniform liquid, the HF energy at any spin polarization is known in closed form~\cite{SM-GiulianiVignale2005}. Our numerical HF energies of the unpolarized, half-polarized and fully polarized liquids at $r_s=2$, extrapolated to an infinite mesh, agree with these exact values within $0.15$~mRy per electron. Our calculation also reproduces the HF phase boundaries between the commensurate crystals of Ref.~\cite{SM-Bernu2011}. We find the transition from the hexagonal to the square crystal, both with $\nu=2$, at $r_s=1.629\pm0.001$, and from the square crystal with $\nu=2$ to the polarized crystal with $\nu=1$ at $r_s=2.605\pm0.001$, against $1.62$ and $2.6$ in Ref.~\cite{SM-Bernu2011}. That work also considers incommensurate crystals, which our commensurate search excludes, and finds them below the commensurate ones at $r_s=1.2$ and $1.5$.

\emph{States near the phase boundaries.}---At $(r_s,\lambda)=(1,0.75)$, $\nu=2$ crystals in the square and triangular unit cells lie below the liquid on meshes up to $12\times12$, but on the $18\times18$ mesh every crystal seed either converges to the liquid or ends above it. We therefore assign the liquid to this point. At $(r_s,\lambda)=(5,0.875)$, the square crystal retains only twofold rotational symmetry. This point lies on a boundary between phases of Fig.~\ref{fig:phase-diagram} of the main text, and the next state, a $g_{-6,6}$ WC, lies only $0.18$~mRy per electron higher. We mark this point with a black dot on the color of the $g_{-6,6}$ WC in that figure and leave this crystal to future study.

\emph{Classification of the states.}---We identify metals by a negative indirect HF gap, where bands $\nu$ and $\nu+1$ overlap in energy, and compute the Chern numbers of insulators from the Berry flux through the plaquettes of the $\kbf$ mesh~\cite{SM-Fukui2005}.

\emph{Self-doping.}---The phase comparison of Fig.~\ref{fig:phase-diagram} of the main text uses unit cells with an integer number $\nu$ of electrons. A slightly denser or sparser lattice gives a crystal with $\nu'$ electrons in a cell of area $\pi\nu'$. Let $\nu^*$ be the filling $\nu'$ at which the energy per electron of a crystal is lowest. The crystal self-dopes if $\nu^*\neq\nu$, so that it holds a non-integer number of electrons per unit cell, and its energy at $\nu^*$ lies below that at $\nu$ by more than the mesh error. A fully spin-polarized crystal occupies one spin block and is thus a crystal of the spinless $\lambda$-jellium model at the same $(r_s,\lambda)$. For such crystals, we scan the filling over the spinless phase diagram at $\lambda\le3$, with the unscreened Coulomb interaction, and find self-doping only toward hole doping, $\nu^*<1$. It lowers the energy by at most about $1$~mRy per electron and changes no phase label in Fig.~\ref{fig:phase-diagram} of the main text for $\lambda\le3$. Reference~\cite{SM-Feng2026} finds a hole-doped crystal of this kind with a gate-screened interaction, and self-doped metallic crystals also arise in rhombohedral graphene~\cite{SM-Dong2026Metallic}.

\begin{figure}[tbp]
\centering
\includegraphics{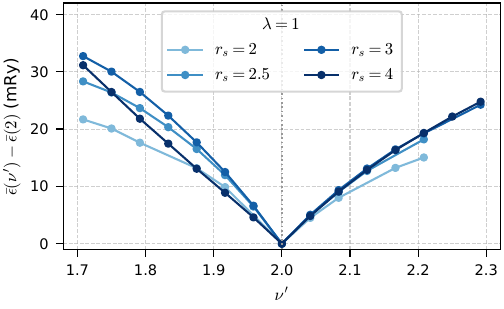}
\caption{\textbf{Energy of the $g_{2,6}$ WC against the filling.} Energy per electron $\bar\epsilon(\nu')$ of the triangular $\nu=2$ unit cell holding $\nu'$ electrons, relative to $\nu'=2$, on the $24\times24$ mesh at $\lambda=1$ and $r_s=2$, $2.5$, $3$ and $4$ (light to dark).}
\label{fig:sm-doping}
\end{figure}

The spin-textured $g_{2,6}$ WC, in contrast, does not self-dope. At $\lambda=1$ and $r_s=2$, $2.5$, $3$ and $4$, its optimal filling $\nu^*$ agrees with $\nu=2$ within error at every point (Fig.~\ref{fig:sm-doping}).

\section{Spin-textured Wigner crystals}
\label{sm:spin-textured}

In this section, we analyze the spin space groups of the three spin-textured WCs and their consequences for band degeneracy, spin winding, and charge distributions.

\emph{Spin space groups.}---In the absence of spin--orbit coupling (SOC), spin rotations and spatial symmetry operations of the lattice act independently. A magnetically ordered state can nevertheless preserve a combination of these operations even when it breaks each of them individually. The set of all combined operations $[C^s\parallel R]$ that leave the spin configuration invariant forms the spin space group~\cite{SM-BrinkmanElliott1966PRSA,SM-Brinkman1966,SM-LitvinOpechowski1974,SM-Liu2022SpinGroup,SM-Corticelli2022,SM-Smejkal2022,SM-Xiao2024SSG,SM-Jiang2024SSG,SM-Chen2024SSG}, where $C^s$ acts on the spin vector and $R$ on the spatial coordinates. While spin space groups remain useful for weak SOC, magnets with strong SOC are conventionally described by magnetic space groups, in which spin and spatial rotations are locked together. In the spinful $\lambda$-jellium model, SOC enters through the parameter $\lambda$. Remarkably, at every $\lambda$, the Hamiltonian retains an independent $U(1)_{S_z}$ spin-rotation symmetry, giving rise to the semidirect-product structure $\mathcal G_H=U(1)_{S_z}\rtimes E(2)$ [Eq.~\eqref{eq:sm-spin-space-group}]. Each spin-textured WC preserves a discrete subgroup of $\mathcal G_H\times\{1,\Top\}$. To classify these subgroups using the conventional spin space group formalism, we explicitly construct a mapping from $\mathcal G_H$ to spin space group operations below.

The reflection $\mathcal M_y$ of Eq.~\eqref{eq:sm-reflection} acts on the spin through $\sigma_x=i\,e^{-i\pi\sigma_x/2}$, which can be viewed as a twofold spin rotation $C_{2x}^{s}$ about the $x$ axis. With $C_z^{s}(\beta)$ the $SO(3)$ rotation of the spin vector about $z$ through $\beta$ that $U_z(\beta)$ induces, we have
\begin{equation}
 C_{2x}^{s} C_z^{s}(\beta) (C_{2x}^{s})^{-1}=C_z^{s}(-\beta),
 \label{eq:sm-mirror-conjugation}
\end{equation}
and the spin space group operation $[C_{2x}^{s}\parallel M_y]$ reproduces the conjugation relation in Eq.~\eqref{eq:sm-reflection-spin}. We can now express the generators of $\mathcal G_H$ in the conventional spin space group notation through the group homomorphism $\Phi$,
\begin{equation}
 \begin{aligned}
 \Phi[U_z(\beta)]&=[C_z^s(\beta)\parallel E],\\
 \Phi[T_{\mathbf v}]&=[E\parallel T_{\mathbf v}],\\
 \Phi[\mathcal R_\theta]&=[E\parallel R_\theta],\\
 \Phi[\mathcal M_y]&=[C_{2x}^s\parallel M_y],
 \end{aligned}
 \label{eq:sm-generator-map}
\end{equation}
where $E$ denotes the identity in the corresponding space and $T_{\mathbf v}$ a translation by $\mathbf v$. On a general element, $\Phi[U_z(\beta)T_{\mathbf v}\mathcal R_\theta\mathcal M_y^{b}]=[C_z^s(\beta)(C_{2x}^s)^{b}\parallel T_{\mathbf v}R_\theta M_y^{b}]$ with $b=0,1$. Since conjugation by $\mathcal M_y$ and $C_{2x}^s$ both reverse the spin rotation angle [Eqs.~\eqref{eq:sm-reflection-spin} and~\eqref{eq:sm-mirror-conjugation}], $\Phi$ preserves the group multiplication law, analogous to the familiar homomorphism from $SU(2)$ to $SO(3)$. The mapping extends naturally to time reversal through
\begin{equation}
 \Phi[\Top]=[-\mathds{1}_3\parallel E],
 \label{eq:sm-time-reversal-map}
\end{equation}
where $\mathds{1}_3$ is the identity matrix in three-dimensional spin space.

We emphasize that the mapping $\Phi$ preserves the group structure but does not, in general, determine how the physical spin density transforms. As we show below in Eq.~\eqref{eq:sm-planar-spin-covariance}, the orbital-dependent phases in Eq.~\eqref{eq:sm-space-rotation} cause the physical spin densities of the two orbitals to transform differently under a spatial rotation.

Each spin-textured WC in Fig.~\ref{fig:afm}(a--c) of the main text preserves a subgroup $\mathcal G_{\mathrm{WC}}$ of $\mathcal G_H\times\{1,\Top\}$, consisting of all symmetry operations that leave its self-consistent one-body density matrix $\rho$ [Eqs.~\eqref{eq:sm-hf-rho} and~\eqref{eq:sm-hf-update}] invariant,
\begin{equation}
 \mathcal G_{\mathrm{WC}}=\left\{g\in\mathcal G_H\times\{1,\Top\}\mid g\rho g^{-1}=\rho\right\}.
 \label{eq:sm-wc-stabilizer}
\end{equation}
The image of this subgroup under $\Phi$ defines the spin space group $\Phi(\mathcal G_{\mathrm{WC}})$, which we use to label the WC. To determine $\mathcal G_{\mathrm{WC}}$, we take each rotation and reflection of the Bravais lattice, with and without time reversal, and search for the accompanying translation and spin rotation $U_z(\beta)$. Since $\rho(\kbf)$ projects onto the occupied Bloch states at $\kbf$, an operation $g$ satisfies Eq.~\eqref{eq:sm-wc-stabilizer} if and only if
\begin{equation*}
 B_g^\dagger(\kbf)B_g(\kbf)=I_2,\qquad
 [B_g(\kbf)]_{ij}=\bra{u_{i,g\kbf}}g\ket{u_{j,\kbf}},
\end{equation*}
where $B_g(\kbf)$ is the overlap matrix between occupied HF states $\ket{u_{j,\kbf}}$ [Eq.~\eqref{eq:sm-hf-update}], $i,j=1,2$ label the occupied bands, $g\kbf$ denotes the momentum transformed by $g$, and $I_2$ is the $2\times2$ identity matrix. The unitarity condition is satisfied at every $\kbf$ to within $10^{-9}$ for the parameter points in Fig.~\ref{fig:afm} of the main text. The search finds each reflection in the form $U_z(\beta_M)\mathcal M_y$, with an angle $\beta_M$ set by the overall orientation of the in-plane spins. We work in the spin frame obtained by rotating every spin of the WC by $-\beta_M/2$ about $z$, in which $U_z(\beta_M)\mathcal M_y$ becomes $\mathcal M_y$ [Eq.~\eqref{eq:sm-reflection-spin}]. The rotations, translations and $\mathcal P\Top$ commute with $U_z$ and are unchanged.

To name $\Phi(\mathcal G_{\mathrm{WC}})$, we give FINDSPINGROUP~\cite{SM-Yu2026FindSpinGroup} a flat layer of in-plane moments generated by $\Phi(\mathcal G_{\mathrm{WC}})$ from one moment at a generic position. The layer serves only to identify the group and is not the spin density of the WC. Following Ref.~\cite{SM-Yu2026FindSpinGroup}, FINDSPINGROUP treats the two-dimensional layer as a three-dimensional structure with mirror symmetry $z\to -z$. Accordingly, the group indices given below follow the three-dimensional spin space group notation of Ref.~\cite{SM-Chen2024SSG}.

\emph{Triangular WCs.}---Both the $g_{2,6}$ and $g_{-6,6}$ WCs have a triangular Bravais lattice with two electrons per unit cell. We choose the origin at the sixfold rotation center $\rbf_0$, determined from the translation accompanying the sixfold operation, and denote the two primitive lattice vectors by $\abf_1$ and $\abf_2$. The symmetry groups of the two WCs share four generators, namely the two primitive translations, the reflection $\mathcal M_y$, and the combined space-inversion and time-reversal operation $\mathcal P\Top$.

Let $C_{nz}^{s}$ and $C_{nz}^{r}$ denote rotations through $2\pi/n$ about the $z$ axis in spin and real space, respectively. Since spatial inversion in two dimensions is equivalent to a twofold rotation about the $z$ axis, Eqs.~\eqref{eq:sm-generator-map} and~\eqref{eq:sm-time-reversal-map} give the following mapping for the four common generators,
\begin{equation}
 \begin{aligned}
 \Phi[T_{\abf_i}]&=[E\parallel T_{\abf_i}],\qquad i=1,2,\\
 \Phi[\mathcal M_y]&=[C_{2x}^{s}\parallel M_y],\\
 \Phi[\mathcal P\Top]&=[-\mathds{1}_3\parallel C_{2z}^{r}].
 \end{aligned}
 \label{eq:sm-tri-map-common}
\end{equation}

The fifth generator is the combined sixfold rotation of Eq.~\eqref{eq:sm-wc-rotations} that gives each WC its name. The two triangular WCs differ in the spin rotation accompanying the same sixfold spatial rotation,
\begin{equation}
 \begin{aligned}
 \Phi[g_{2,6}]&=\Phi[U_z(\pi)\mathcal R_{\pi/3}]
 =[C_{2z}^{s}\parallel C_{6z}^{r}],\\
 \Phi[g_{-6,6}]&=\Phi[U_z(-\pi/3)\mathcal R_{\pi/3}]
 =[(C_{6z}^{s})^{-1}\parallel C_{6z}^{r}].
 \end{aligned}
 \label{eq:sm-tri-map-sixfold}
\end{equation}
Together with the four common generators, these operations yield the spin space groups \texttt{191.174.1.1.P1} and \texttt{191.6.1.1.P} for the $g_{2,6}$ and $g_{-6,6}$ WCs, respectively.

The distinction between the two spin space groups becomes particularly clear upon squaring their sixfold generators,
\begin{equation}
 \begin{aligned}
 \Phi[g_{2,6}^{\,2}]&=[E\parallel C_{3z}^{r}],\\
 \Phi[g_{-6,6}^{\,2}]&=[(C_{3z}^{s})^{-1}\parallel C_{3z}^{r}].
 \end{aligned}
 \label{eq:sm-tri-map-squares}
\end{equation}
A spatial rotation by $2\pi/3$ alone leaves $\rho$ of the $g_{2,6}$ WC invariant, whereas the $g_{-6,6}$ WC requires an additional spin rotation by $-2\pi/3$. Since the identity and a threefold spin rotation cannot be related by a change of spin reference frame, the two WCs belong to distinct spin space groups.

In contrast, the cubes of the two sixfold generators coincide,
\begin{equation}
 \Phi[g_{2,6}^{\,3}]=\Phi[g_{-6,6}^{\,3}]
 =[C_{2z}^{s}\parallel C_{2z}^{r}],
 \label{eq:sm-tri-map-cubes}
\end{equation}
corresponding to spatial inversion accompanied by a spin rotation through $\pi$. Combining this operation with $\mathcal P\Top$ gives the spin-only symmetry $U_z(\pi)\Top$, which reverses the out-of-plane spin component and leaves the in-plane components unchanged. Denoting this reflection across the $xy$ plane in spin space by $M_z^s$, we obtain
\begin{equation}
 \Phi[U_z(\pi)\Top]=[M_z^s\parallel E].
 \label{eq:sm-tri-map-spin-only}
\end{equation}
Invariance under this spin-only reflection requires the out-of-plane spin density to vanish identically, thereby enforcing the coplanarity of the spin textures in both triangular WCs.

\emph{Square WC.}---The $g_{2,4}$ WC has a square Bravais lattice with two electrons per unit cell. We choose the origin at the center of a fourfold spatial rotation $\mathcal R_{\pi/2}(\mathbf 0)$ without an accompanying spin rotation. We denote the primitive lattice vectors along the $x$ and $y$ axes by $\abf_1$ and $\abf_2$, respectively. We denote half a unit-cell diagonal by $\boldsymbol\tau=(\abf_1+\abf_2)/2$.

In addition to the two primitive translations and the reflection $\mathcal M_y$, the symmetry group of the square WC is generated by the fourfold rotation $\mathcal R_{\pi/2}(\mathbf 0)$ about the origin and the two combined translations $U_z(\pi)T_{\boldsymbol\tau}$ and $\Top T_{\boldsymbol\tau}$. Using Eqs.~\eqref{eq:sm-generator-map} and~\eqref{eq:sm-time-reversal-map}, we obtain the spin space group representations of these six generators,
\begin{equation}
 \begin{aligned}
 \Phi[T_{\abf_i}]&=[E\parallel T_{\abf_i}],\qquad i=1,2,\\
 \Phi[\mathcal M_y]&=[C_{2x}^{s}\parallel M_y],\\
 \Phi[\mathcal R_{\pi/2}(\mathbf 0)]&=[E\parallel C_{4z}^{r}],\\
 \Phi[U_z(\pi)T_{\boldsymbol\tau}]&=[C_{2z}^{s}\parallel T_{\boldsymbol\tau}],\\
 \Phi[\Top T_{\boldsymbol\tau}]&=[-\mathds{1}_3\parallel T_{\boldsymbol\tau}].
 \end{aligned}
 \label{eq:sm-square-generators}
\end{equation}
These generators yield the spin space group \texttt{123.83.2.11.P3}.

A distinctive feature of the square WC is the presence of two inequivalent fourfold rotation centers. While the fourfold rotation about the origin preserves the WC without an additional spin rotation, a fourfold rotation about the midpoint of a unit-cell edge must be accompanied by a spin rotation through $\pi$. To see this, we combine $\mathcal R_{\pi/2}(\mathbf 0)$ with the half translation accompanied by a spin rotation,
\begin{equation}
 \begin{aligned}
 g_{2,4}&=U_z(\pi)T_{\boldsymbol\tau}\mathcal R_{\pi/2}(\mathbf 0)\\
 &=U_z(\pi)\mathcal R_{\pi/2}(\abf_2/2).
 \end{aligned}
 \label{eq:sm-square-shifted-rotation}
\end{equation}
Denoting a fourfold spatial rotation about a point $\mathbf c$ by $C_{4z}^{r}(\mathbf c)$, we obtain
\begin{equation}
 \Phi[g_{2,4}]=[C_{2z}^{s}\parallel C_{4z}^{r}(\abf_2/2)].
 \label{eq:sm-square-map-fourfold}
\end{equation}
This is the combined fourfold rotation of Eq.~\eqref{eq:sm-wc-rotations} that gives the $g_{2,4}$ WC its name, with $\rbf_0=\abf_2/2$ the midpoint of a unit-cell edge, as in Fig.~\ref{fig:afm}(c) of the main text.

Squaring $\mathcal R_{\pi/2}(\mathbf 0)$ gives spatial inversion about the origin,
\begin{equation}
 \Phi[\mathcal P]=\Phi[\mathcal R_{\pi/2}^{\,2}(\mathbf 0)]=[E\parallel C_{2z}^{r}].
 \label{eq:sm-square-inversion}
\end{equation}
Combining this inversion with $\Top T_{\boldsymbol\tau}$ yields inversion about $\boldsymbol\tau/2$ accompanied by time reversal,
\begin{equation}
 \Phi[\Top T_{\boldsymbol\tau}\mathcal P]=[-\mathds{1}_3\parallel C_{2z}^{r}(\boldsymbol\tau/2)],
 \label{eq:sm-square-pt}
\end{equation}
where $C_{2z}^{r}(\boldsymbol\tau/2)$ denotes a twofold spatial rotation about $\boldsymbol\tau/2$. Thus, the square WC preserves both spatial inversion and $\mathcal P\Top$, with different inversion centers.

Finally, the product of the two combined half translations, taking the inverse of the second, gives
\begin{equation}
 \begin{aligned}
 \Phi\!\left[U_z(\pi)T_{\boldsymbol\tau}(\Top T_{\boldsymbol\tau})^{-1}\right]
 &=\Phi[U_z(\pi)\Top]\\
 &=[M_z^s\parallel E].
 \end{aligned}
 \label{eq:sm-square-spin-only}
\end{equation}
The square WC therefore shares the spin-only reflection symmetry of Eq.~\eqref{eq:sm-tri-map-spin-only} with the two triangular WCs, enforcing the coplanarity of its spin texture.

\emph{$\mathcal P\Top$ keeps the Hartree--Fock bands Kramers degenerate.}---Let $\Theta$ denote $\mathcal P\Top$ about $\rbf_0$ in the triangular WCs and about $\boldsymbol\tau/2$ in the square WC. A shift of the inversion center leaves $\Theta^2=-1$. The density matrix is invariant under $\Theta$, and so are the Hartree and Fock fields of Eqs.~\eqref{eq:sm-hf-hartree} and \eqref{eq:sm-hf-fock} built from it:
\begin{equation}
 \Theta h_{\mathrm{HF}}(\kbf)\Theta^{-1}=h_{\mathrm{HF}}(\kbf).
 \label{eq:sm-pt-hf}
\end{equation}

Each HF eigenstate $\ket{u_{j\kbf}}$ thus has the partner $\Theta\ket{u_{j\kbf}}$ at the same energy and momentum, and antiunitarity with Eq.~\eqref{eq:sm-pt} makes the two orthogonal, $\bra{u_{j\kbf}}\Theta\ket{u_{j\kbf}}=0$. In all three spin-textured WCs, the two occupied HF bands and the two lowest empty ones form Kramers pairs, and a gap separates the occupied pair from the empty one. The energy splitting within each pair is at most $4.4\times10^{-14}$~Ry over the whole $12\times12$ mesh, at the precision of the diagonalization.

\emph{The rotation symmetries fix the spin winding of each orbital.}---The in-plane spin has a vortex at $\rbf_0$ in the $g_{2,6}$ WC and an antivortex in the $g_{-6,6}$ WC [Fig.~\ref{fig:afm}(e,f) of the main text]. Let $\hat\psi_{as}(\rbf)$ annihilate an electron in orbital $a=1,2$ with spin $s=\up,\dw$ at $\rbf$, projected onto the basis of Eq.~\eqref{eq:sm-basis}. In units of $\hbar/2$, the complex in-plane spin density is the sum of the contributions $s_a^+$ of the two orbitals,
\begin{equation}
 s_x(\rbf)+i s_y(\rbf)=s_1^+(\rbf)+s_2^+(\rbf),\qquad
 s_a^+(\rbf)=2\expect{\hat\psi^\dg_{a\up}(\rbf)\hat\psi_{a\dw}(\rbf)}.
 \label{eq:sm-orbital-spin}
\end{equation}
Under $U_z(\beta)\mathcal R_\theta(\rbf_0)$, the spin rotation $U_z(\beta)$ multiplies $s_a^+$ by $e^{i\beta}$. By Eq.~\eqref{eq:sm-space-rotation}, the second orbital carries angular momentum $-1$ for spin up and $+1$ for spin down. Consequently, the orbital phases contribute a factor $e^{-2i\theta}$ to $s_2^+$. For a state invariant under this operation and a displacement $\boldsymbol\varrho$ from $\rbf_0$,
\begin{equation}
 s_a^+(\rbf_0+R_\theta\boldsymbol\varrho)
 =e^{i[\beta-2(a-1)\theta]}s_a^+(\rbf_0+\boldsymbol\varrho).
 \label{eq:sm-planar-spin-covariance}
\end{equation}
Let $\varrho$ and $\varphi$ be the length and polar angle of $\boldsymbol\varrho$. An angular harmonic $e^{im_a\varphi}$ with integer $m_a$ can appear in $s_a^+$ only if
\begin{equation}
 m_a\theta\equiv\beta-2(a-1)\theta\pmod{2\pi}.
 \label{eq:sm-winding-rule}
\end{equation}

The $g_{2,6}$ WC has $\theta=\pi/3$ and $\beta=\pi$ [Eq.~\eqref{eq:sm-wc-rotations}], which allows $m_1\equiv3$ modulo $6$ and $m_2\equiv1$. The $g_{-6,6}$ WC has $\beta=-\pi/3$, which allows $m_1\equiv-1$ and $m_2\equiv3$. In a smooth texture, a harmonic of index $m_a$ vanishes near $\rbf_0$ at least as fast as $\varrho^{|m_a|}$. The harmonics with $|m_a|=1$, namely $m_2=+1$ in the $g_{2,6}$ WC and $m_1=-1$ in the $g_{-6,6}$ WC, therefore dominate near $\rbf_0$ when nonzero. The spin direction then turns by $+2\pi$ in the $g_{2,6}$ WC and by $-2\pi$ in the $g_{-6,6}$ WC on a small counterclockwise circuit around $\rbf_0$.

The $g_{2,4}$ WC has $\theta=\pi/2$ and $\beta=\pi$ about its fourfold center $\rbf_0$ [Eq.~\eqref{eq:sm-wc-rotations}], which allows $m_1\equiv2$ modulo $4$ and $m_2\equiv0$. The second orbital can therefore carry in-plane spin at $\rbf_0$, and in the $g_{2,4}$ WC it does. Its in-plane spin is nonzero at $\rbf_0$ and has no core there. Because the rotation reverses $s_1^+$ but keeps $s_2^+$, the magnitude $\abs{\mathbf s_\parallel}$ of their sum is only twofold symmetric about $\rbf_0$ [Fig.~\ref{fig:afm}(g) of the main text].

\begin{figure*}[tbp]
\centering
\includegraphics[width=0.5243\textwidth]{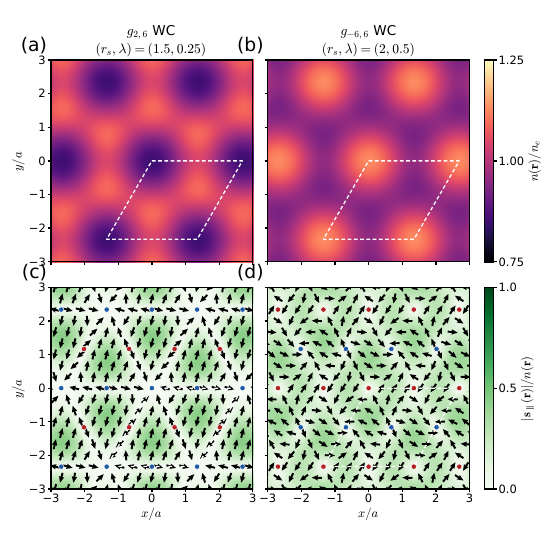}
\caption{\textbf{Charge and in-plane spin of the $g_{2,6}$ WC with honeycomb charge and the $g_{-6,6}$ WC with paired charge.} (a,c) Honeycomb charge, with one electron on each threefold point and $\rbf_0$ at the center of a hexagon. (b,d) Paired charge, with both electrons of a unit cell at $\rbf_0$. Quantities, markers and color scales are as in Fig.~\ref{fig:afm} of the main text.}
\label{fig:sm-textures}
\end{figure*}

\emph{Either triangular WC can have paired or honeycomb charge.}---The charge density $n(\rbf)=\sum_{as}\expect{\hat\psi^\dg_{as}(\rbf)\hat\psi_{as}(\rbf)}$ pairs each operator with its own Hermitian conjugate, so the phases that the spin rotation and Eq.~\eqref{eq:sm-space-rotation} attach to $\hat\psi_{as}$ cancel. The charge density of either WC is therefore invariant under the spatial rotation $\mathcal R_{\pi/3}(\rbf_0)$ alone, without a spin rotation. In the paired pattern, both electrons of a unit cell occupy one site at $\rbf_0$. In the honeycomb pattern, each of the two sites carries one electron and $\rbf_0$ lies at the center of a hexagon. The $g_{2,6}$ WC exhibits the paired pattern at $(r_s,\lambda)=(3,1)$, with a ring-shaped site [Fig.~\ref{fig:afm}(a) of the main text], and the honeycomb pattern at $(1.5,0.25)$ [Fig.~\ref{fig:sm-textures}(a,c)]. The $g_{-6,6}$ WC exhibits the paired pattern at $(2,0.5)$, with the charge peaked at $\rbf_0$ [Fig.~\ref{fig:sm-textures}(b,d)], and the honeycomb pattern at $(1.5,2)$ [Fig.~\ref{fig:afm}(b) of the main text]. Since both spin-textured WCs can exhibit either charge distribution, we distinguish them by their spin space group symmetries rather than their charge distributions.

\section{Quantum distance and non-Abelian quantum geometry}
\label{sm:exchange-distance}
\label{sm:geometry}

In this section, we show how the Fock energy is related to the quantum distance between occupied Bloch subspaces and how the non-Abelian quantum geometry governs its behavior at small momentum transfers.

\emph{Fock energy and quantum distance.}---We compare the QSH crystal and the $g_{2,6}$ WC, the reference state in Table~\ref{tab:three-states} of the main text. Both crystals have two occupied Hartree--Fock (HF) bands at every crystal momentum on the same triangular lattice, $\nu=2$. Their Fock energy per electron is $E_{\mathrm F}$ of Eq.~\eqref{eq:sm-exchange-trace}.

At zero temperature, the two lowest-energy HF bands are occupied at every $\kbf$ in both insulating crystals. Let $U(\kbf)$ be the $2N_{\mathrm{orb}}\times 2$ matrix whose columns are the orthonormal coefficient vectors of these two occupied HF states in the basis of Eq.~\eqref{eq:sm-basis}. At self-consistency, Eq.~\eqref{eq:sm-hf-update} reduces to
\begin{equation}
 \rho(\kbf)=U(\kbf)U^\dg(\kbf).
 \label{eq:sm-occupied-projector}
\end{equation}
The density vertex in Eq.~\eqref{eq:sm-hf-vertex} connects the two occupied subspaces through the $2\times2$ matrix
\begin{equation}
 M(\kbf,\qbf)=U^\dg(\kbf)\Lambda(\qbf,\kbf)U(\kbf').
 \label{eq:sm-occupied-vertex}
\end{equation}
Inserting Eq.~\eqref{eq:sm-occupied-projector} into the trace in Eq.~\eqref{eq:sm-exchange-trace} and cyclically permuting the factors gives
\begin{equation}
 \mathrm{Tr}\!\left[\rho(\kbf)\Lambda(\qbf,\kbf)\rho(\kbf')\Lambda^\dg(\qbf,\kbf)\right]
 =\sum_{n,m=1}^{2}|M_{nm}(\kbf,\qbf)|^2,
 \label{eq:sm-occupied-trace}
\end{equation}
where $n$ and $m$ label occupied bands at $\kbf$ and $\kbf'$, respectively.

The matrix element $M_{nm}(\kbf,\qbf)$ in Eq.~\eqref{eq:sm-occupied-vertex} is the density form factor between two occupied HF states. To express it in terms of their cell-periodic Bloch wave functions, let $\ket{u_{n\kbf}}$ denote the cell-periodic state reconstructed from column $n$ of $U(\kbf)$, including the orbital spinors in Eq.~\eqref{eq:sm-basis} and normalized over one unit cell. Since the momentum transfer $\qbf$ can extend beyond the first BZ, we write
\begin{equation}
 \kbf+\qbf=\kbf'+\Gbf,
 \label{eq:sm-exchange-folding}
\end{equation}
where $\kbf'$ lies in the first BZ and $\Gbf$ is a reciprocal lattice vector. In the matrix element of the density operator $e^{-i\qbf\cdot\rbf}$, the Bloch phases of the two HF states combine with the density operator to give $e^{i(\kbf'-\kbf-\qbf)\cdot\rbf}=e^{-i\Gbf\cdot\rbf}$. This phase can be absorbed into the cell-periodic state at $\kbf'$ by extending it beyond the first BZ according to
\begin{equation}
 \ket{u_{m,\kbf'+\Gbf}}=e^{-i\Gbf\cdot\rbf}\ket{u_{m\kbf'}}.
 \label{eq:sm-exchange-periodic-extension}
\end{equation}
The density form factor thus reduces to an overlap between cell-periodic Bloch states,
\begin{equation}
 M_{nm}(\kbf,\qbf)
 =\bra{u_{n\kbf}}e^{-i\Gbf\cdot\rbf}\ket{u_{m\kbf'}}
 =\langle u_{n\kbf}|u_{m,\kbf+\qbf}\rangle .
 \label{eq:sm-exchange-physical-overlap}
\end{equation}
The extension in Eq.~\eqref{eq:sm-exchange-periodic-extension} applies to the entire cell-periodic wave function without additional truncation or renormalization.

For either crystal, the squared quantum distance between its two occupied subspaces is defined as~\cite{SM-MarzariVanderbilt1997}
\begin{equation}
 d^2(\kbf,\qbf)=2-\sum_{n,m=1}^{2}
 \left|\langle u_{n\kbf}|u_{m,\kbf+\qbf}\rangle\right|^2 .
 \label{eq:sm-exchange-distance}
\end{equation}
The sum is invariant under independent unitary changes of basis within the two occupied subspaces. Combining Eqs.~\eqref{eq:sm-occupied-trace}, \eqref{eq:sm-exchange-physical-overlap}, and \eqref{eq:sm-exchange-distance} with Eq.~\eqref{eq:sm-exchange-trace} gives
\begin{equation}
 E_{\mathrm F}=-\frac{1}{2N\mathcal A}
 \sum_{\kbf}^{\mathrm{BZ}}\sum_{\qbf\ne\mathbf 0} V(\qbf)
 \left[2-d^2(\kbf,\qbf)\right]+\xi_{\mathrm M}.
 \label{eq:sm-exchange-single-state}
\end{equation}
As shown in Table~\ref{tab:three-states} of the main text, at $(r_s,\lambda)=(3,1)$, the $g_{2,6}$ WC is energetically favored over the QSH crystal despite its higher kinetic energy, primarily because of its lower Fock energy. To understand the geometric origin of this lower Fock energy, we consider the difference in squared quantum distances between the two crystals at each $\kbf$ and $\qbf$,
\begin{equation}
 \Delta d^2(\kbf,\qbf)=d^2_{\mathrm{QSH}}(\kbf,\qbf)
 -d^2_{g_{2,6}}(\kbf,\qbf).
 \label{eq:sm-exchange-distance-difference}
\end{equation}
The two crystals share the same simulation cell, interaction, and momentum mesh. We evaluate Eq.~\eqref{eq:sm-exchange-single-state} for both crystals using the same plane-wave cutoff. Taking the difference and using Eq.~\eqref{eq:sm-exchange-distance-difference}, we find
\begin{equation}
 \Delta E_{\mathrm F}
 \equiv E_{\mathrm F}^{\mathrm{QSH}}-E_{\mathrm F}^{g_{2,6}}
 =\frac{1}{2N\mathcal A}\sum_{\kbf}^{\mathrm{BZ}}\sum_{\qbf\ne\mathbf 0}
 V(\qbf)\,\Delta d^2(\kbf,\qbf).
 \label{eq:sm-exchange-difference}
\end{equation}
Equation~\eqref{eq:sm-exchange-difference} is exact within the projected HF model at the chosen cutoff and mesh.

\emph{Momentum-resolved exchange energy.}---To group the terms in Eq.~\eqref{eq:sm-exchange-difference} by momentum transfer magnitude $q=|\qbf|$, let $\mathcal S_q$ be the set of distinct transfer vectors of length $q$ on the common mesh and let $N_q$ be their number. For a scalar function $B(\qbf)$, we define the angular average at fixed $q$ as
\begin{equation}
 \langle B(\qbf)\rangle_q
 =\frac{1}{N_q}\sum_{\qbf\in\mathcal S_q} B(\qbf)
 \;\longrightarrow\;
 \frac{1}{2\pi}\int_0^{2\pi}d\varphi\, B(q\cos\varphi,q\sin\varphi).
 \label{eq:sm-shell-average}
\end{equation}
The sum applies to the finite momentum mesh, and the integral gives the corresponding angular average in the continuum limit.
For the QSH crystal relative to the $g_{2,6}$ WC, we define the Fock energy difference per electron per unit transfer magnitude shown in Fig.~\ref{fig:exchange-transfer} of the main text as
\begin{equation}
 \Delta\varepsilon_{\mathrm F}(q)
 \equiv\frac{qV(q)}{4\pi N}\sum_{\kbf}^{\mathrm{BZ}}
 \left\langle\Delta d^2(\kbf,\qbf)\right\rangle_q .
 \label{eq:sm-shell-energy}
\end{equation}
The total Fock energy difference per electron is then
\begin{equation}
 \Delta E_{\mathrm F}
 =\sum_{q>0}\frac{2\pi N_q}{\mathcal A q}\,\Delta\varepsilon_{\mathrm F}(q)
 \;\longrightarrow\;
 \int_0^\infty dq\,\Delta\varepsilon_{\mathrm F}(q).
 \label{eq:sm-radial-integral}
\end{equation}
Here, the arrow denotes the continuum limit, in which $\sum_{\qbf}\to\frac{\mathcal A}{(2\pi)^2}\int d^2q$. Thus, the area under the curve in Fig.~\ref{fig:exchange-transfer} of the main text gives the total Fock energy difference per electron.

\emph{Non-Abelian quantum geometric tensor.}---To study the quantum distance at small momentum transfers, we consider two occupied HF bands separated by a gap from the empty bands. The matrix $U(\kbf)$ in Eq.~\eqref{eq:sm-occupied-projector} contains the expansion coefficients of the two occupied HF states in the basis of Eq.~\eqref{eq:sm-basis}. The corresponding cell-periodic Bloch wave functions form the two columns of $W(\kbf)$,
\begin{equation}
 [W(\kbf)]_n(\rbf)=\frac{1}{\sqrt{\mathcal A_{\mathrm{cell}}}}
 \sum_{m,s} U_{ms,n}(\kbf)\,e^{i\Gbf_m\cdot\rbf}
 \ket{s}\otimes\zeta^s_{\kbf+\Gbf_m},
 \label{eq:sm-occupied-wavefunctions}
\end{equation}
where $n=1,2$ labels the occupied bands and $\mathcal A_{\mathrm{cell}}$ is the unit-cell area. The projector onto the occupied subspace is
\begin{equation}
 P(\kbf)=W(\kbf)W^\dg(\kbf).
 \label{eq:sm-physical-projector}
\end{equation}

Let $i,j=x,y$ label Cartesian momentum components and $\partial_i$ denote differentiation with respect to $k_i$. With $I$ denoting the identity operator, we define the Berry connection $\mathcal A_i$ and the quantum geometric tensor $\mathcal Q_{ij}$ as $2\times2$ matrices in the basis of the two occupied states~\cite{SM-ProvostVallee1980,SM-Ma2010},
\begin{align}
 \mathcal A_i&=-iW^\dg\partial_iW, \label{eq:sm-berry-connection}\\
 \mathcal Q_{ij}&=(\partial_i W)^\dg(I-P)\partial_j W .
 \label{eq:sm-quantum-tensor}
\end{align}
The symmetric and antisymmetric parts in the spatial indices give the Hermitian matrix-valued metric $\mathcal G_{ij}$ and Berry curvature $\mathcal F_{ij}$,
\begin{align}
 \mathcal G_{ij}&=\tfrac12(\mathcal Q_{ij}+\mathcal Q_{ji}), \label{eq:sm-matrix-metric}\\
 \mathcal F_{ij}&=-i(\mathcal Q_{ij}-\mathcal Q_{ji}).
 \label{eq:sm-matrix-curvature}
\end{align}

Under a $U(2)$ gauge transformation $W(\kbf)\to W(\kbf)R(\kbf)$, the quantum geometric tensor, quantum metric, and Berry curvature transform covariantly,
\begin{equation}
 \mathcal B_{ij}\to R^\dg\mathcal B_{ij}R,
 \qquad \mathcal B_{ij}\in\{\mathcal Q_{ij},\mathcal G_{ij},\mathcal F_{ij}\}.
 \label{eq:sm-tensor-gauge}
\end{equation}
We denote the trace over the doublet by $\mathrm{Tr}_2$ and the trace over the two momentum directions by $\operatorname{tr}$. The gauge-invariant metric in the main text and its spatial trace are
\begin{align}
 g_{ij}&=\mathrm{Tr}_2\,\mathcal G_{ij}, \label{eq:sm-occupied-metric}\\
 \operatorname{tr}g&=g_{xx}+g_{yy}.
 \label{eq:sm-spatial-trace}
\end{align}
With momentum measured in $a^{-1}$, the metric and curvature are measured in $a^2$.

To relate the quantum metric to the quantum distance, we rewrite Eq.~\eqref{eq:sm-exchange-distance} as
\begin{equation}
 d^2(\kbf,\qbf)=\mathrm{Tr}_2\!\left[
 W^\dg(\kbf+\qbf)[I-P(\kbf)]W(\kbf+\qbf)\right].
 \label{eq:sm-projector-distance}
\end{equation}
Since $[I-P(\kbf)]W(\kbf)=0$, expanding $W(\kbf+\qbf)$ to first order in $\qbf$ and using Eqs.~\eqref{eq:sm-quantum-tensor}, \eqref{eq:sm-matrix-metric}, and \eqref{eq:sm-occupied-metric}, we obtain
\begin{equation}
 d^2(\kbf,\qbf)=\sum_{i,j=x,y}g_{ij}(\kbf)q_iq_j+O(q^3).
 \label{eq:sm-distance-expansion}
\end{equation}
Thus, at small $q$, the quantum metric at $\kbf$ determines the leading quadratic term in the squared quantum distance between the occupied subspaces at $\kbf$ and $\kbf+\qbf$.

\emph{Small-momentum behavior of the Fock energy.}---We now use Eq.~\eqref{eq:sm-distance-expansion} to determine the small-$q$ behavior of the momentum-resolved Fock energy difference $\Delta\varepsilon_{\mathrm F}(q)$ defined in Eq.~\eqref{eq:sm-shell-energy}. Since the angular average in Eq.~\eqref{eq:sm-shell-average} assigns equal weight to opposite momentum transfers $\qbf$ and $-\qbf$, all odd-order terms in the expansion of the squared quantum distance cancel. For Cartesian indices $i,j,\ell=x,y$, define the symmetric cubic Taylor coefficient
\begin{equation}
 T_{ij\ell}(\kbf)=\frac{1}{3!}
 \left.\frac{\partial^3 d^2(\kbf,\qbf)}
 {\partial q_i\,\partial q_j\,\partial q_\ell}\right|_{\qbf=\mathbf 0}.
 \label{eq:sm-distance-cubic-coefficient}
\end{equation}
Keeping this term in Eq.~\eqref{eq:sm-distance-expansion} gives
\begin{equation}
 d^2(\kbf,\pm\qbf)=\sum_{i,j=x,y}g_{ij}(\kbf)q_iq_j
 \ \pm\!\!\sum_{i,j,\ell=x,y}T_{ij\ell}(\kbf)q_iq_jq_\ell+O(q^4).
 \label{eq:sm-opposite-transfer-expansion}
\end{equation}
The cubic terms in Eq.~\eqref{eq:sm-opposite-transfer-expansion} have opposite signs at $\pm\qbf$. Their cancellation in the pair average leaves
\begin{equation}
 \frac{d^2(\kbf,\qbf)+d^2(\kbf,-\qbf)}{2}
 =\sum_{i,j=x,y}g_{ij}(\kbf)q_iq_j+O(q^4).
 \label{eq:sm-opposite-transfer-average}
\end{equation}
Equation~\eqref{eq:sm-opposite-transfer-average} shows that averaging over opposite momentum transfers cancels the cubic term. Averaging over all directions of $\qbf$ at fixed $q=|\qbf|$ [Eq.~\eqref{eq:sm-shell-average}] then gives
\begin{equation}
 \langle q_iq_j\rangle_q=\tfrac12 q^2\delta_{ij},
 \label{eq:sm-angular-moment}
\end{equation}
where $\delta_{ij}$ is the Kronecker delta.
Equation~\eqref{eq:sm-angular-moment} also holds for discrete momentum shells with fourfold or sixfold rotational symmetry, whereas inversion symmetry alone only guarantees the cancellation of odd-order terms. When both conditions hold, Eqs.~\eqref{eq:sm-opposite-transfer-average}, \eqref{eq:sm-angular-moment}, and \eqref{eq:sm-spatial-trace} give
\begin{equation}
 \langle d^2(\kbf,\qbf)\rangle_q
 =\tfrac12 q^2\operatorname{tr}g(\kbf)+O(q^4).
 \label{eq:sm-mean-distance}
\end{equation}
As in Eq.~\eqref{eq:sm-exchange-distance-difference}, define
\begin{equation}
 \Delta g_{ij}(\kbf)=g_{ij}^{\mathrm{QSH}}(\kbf)-g_{ij}^{g_{2,6}}(\kbf).
 \label{eq:sm-metric-difference}
\end{equation}
Subtracting Eq.~\eqref{eq:sm-mean-distance} for the spin-textured WC from that for the QSH crystal gives
\begin{equation}
 \langle\Delta d^2(\kbf,\qbf)\rangle_q
 =\tfrac12 q^2\operatorname{tr}\Delta g(\kbf)+O(q^4).
 \label{eq:sm-mean-distance-difference}
\end{equation}
When we substitute Eqs.~\eqref{eq:sm-mean-distance-difference} and~\eqref{eq:sm-coulomb-transfer} into Eq.~\eqref{eq:sm-shell-energy}, we obtain
\begin{equation}
 \Delta\varepsilon_{\mathrm F}(q)=
 \frac{q^2}{2Nr_s}\sum_{\kbf}^{\mathrm{BZ}}\operatorname{tr}\Delta g(\kbf)+O(q^4).
 \label{eq:sm-exchange-quadratic}
\end{equation}
The quadratic dependence of $\Delta\varepsilon_{\mathrm F}(q)$ predicted by Eq.~\eqref{eq:sm-exchange-quadratic} is shown by the red dashed curve in Fig.~\ref{fig:exchange-transfer} of the main text.

\emph{Lower bounds on the quantum metric.}---The metric and curvature in Eqs.~\eqref{eq:sm-matrix-metric} and \eqref{eq:sm-matrix-curvature} arise from the same positive semidefinite quantum geometric tensor. We specialize the non-Abelian trace bound~\cite{SM-Yu2025WilsonBound} to the occupied doublet (see also Refs.~\cite{SM-Lim2026Quaternion,SM-Zhao2026SecondChern,SM-Hwang2026Quaternionic} for related bounds and non-Abelian geometry). For a single band, the bound reduces to the familiar trace inequality~\cite{SM-Roy2014,SM-OzawaMera2021}. Let $X_i=(I-P)\partial_i W$. Since $I-P$ is an orthogonal projector, Eq.~\eqref{eq:sm-quantum-tensor} gives $\mathcal Q_{ij}=X_i^\dg X_j$. For any unit vector $v$ in the two-dimensional occupied frame, we therefore have
\begin{equation}
 \begin{aligned}
 0\leq\|(X_x\pm iX_y)v\|^2
 &=v^\dg[\mathcal Q_{xx}+\mathcal Q_{yy}
       \pm i(\mathcal Q_{xy}-\mathcal Q_{yx})]v\\
 &=v^\dg(\mathcal G_{xx}+\mathcal G_{yy}\mp\mathcal F_{xy})v .
 \end{aligned}
 \label{eq:sm-tensor-positivity}
\end{equation}

Since $\mathcal P\Top$ symmetry leaves each $\kbf$ invariant and reverses the sign of the Berry curvature trace, this trace must vanish at every $\kbf$.
\begin{equation}
 \mathrm{Tr}_2\,\mathcal F_{xy}(\kbf)=0.
 \label{eq:sm-traceless-curvature}
\end{equation}
The traceless Hermitian curvature matrix can therefore be written as
\begin{equation}
 \mathcal F_{xy}(\kbf)=\mathbf f(\kbf)\cdot\boldsymbol\eta,
 \label{eq:sm-su2-curvature}
\end{equation}
where $\boldsymbol\eta$ denotes the three Pauli matrices acting on the occupied doublet and $\mathbf f$ is a real three-component vector. The two gauge-invariant eigenvalues of $\mathcal F_{xy}(\kbf)$ are $\pm|\mathbf f(\kbf)|$, where $|\mathbf f(\kbf)|=\sqrt{\mathbf f(\kbf)\cdot\mathbf f(\kbf)}$ is their common magnitude. Applying Eq.~\eqref{eq:sm-tensor-positivity} to the orthonormal eigenvectors $v_\pm$ of $\mathcal F_{xy}(\kbf)$ with eigenvalues $\pm|\mathbf f(\kbf)|$, respectively, and summing the two inequalities yields
\begin{equation}
 \operatorname{tr}g(\kbf)\geq 2|\mathbf f(\kbf)|.
 \label{eq:sm-local-metric-bound}
\end{equation}

In the QSH crystal, conservation of $S_z$ allows us to relate the bound in Eq.~\eqref{eq:sm-local-metric-bound} to the Chern numbers of the two occupied spin bands. In the spin basis, the Berry curvature matrix is diagonal, with diagonal elements $\Omega_s$ denoting the Berry curvature of each occupied spin band $s=\up,\dw$,
\begin{equation}
 \mathcal F_{xy}(\kbf)=
 \begin{pmatrix}\Omega_\up(\kbf)&0\\0&\Omega_\dw(\kbf)\end{pmatrix}.
 \label{eq:sm-spin-curvature}
\end{equation}
Comparing Eq.~\eqref{eq:sm-spin-curvature} with Eqs.~\eqref{eq:sm-traceless-curvature} and~\eqref{eq:sm-su2-curvature}, we obtain
\begin{equation}
 \Omega_\dw(\kbf)=-\Omega_\up(\kbf),
 \qquad |\mathbf f(\kbf)|=|\Omega_\up(\kbf)|.
 \label{eq:sm-opposite-curvatures}
\end{equation}
The Chern number of each occupied spin band is
\begin{equation}
 C_{s}=\frac{1}{2\pi}\int_{\mathrm{BZ}}d^2k\,\Omega_{s}(\kbf).
 \label{eq:sm-spin-chern}
\end{equation}
Integrating Eq.~\eqref{eq:sm-local-metric-bound} and applying the triangle inequality to each spin sector separately gives the spin-conserving bound of Ref.~\cite{SM-Jankowski2025SpinBounds},
\begin{equation}
 \begin{aligned}
 \int_{\mathrm{BZ}}d^2k\,\operatorname{tr}g_{\mathrm{QSH}}(\kbf)
 &\geq 2\int_{\mathrm{BZ}}d^2k\,|\mathbf f_{\mathrm{QSH}}(\kbf)|\\
 &=\sum_{s=\up,\dw}\int_{\mathrm{BZ}}d^2k\,|\Omega_{s}(\kbf)|\\
 &\geq\sum_{s=\up,\dw}\left|\int_{\mathrm{BZ}}d^2k\,\Omega_{s}(\kbf)\right|\\
 &=2\pi\left(|C_\up|+|C_\dw|\right).
 \end{aligned}
 \label{eq:sm-integrated-spin-bound}
\end{equation}
For the QSH crystal in the main text the spin-up and spin-down Chern numbers are $+1$ and $-1$, respectively. Equation~\eqref{eq:sm-integrated-spin-bound} therefore yields the dimensionless bound
\begin{equation}
 \boxed{\displaystyle
 \int_{\mathrm{BZ}}d^2k\,\operatorname{tr}g_{\mathrm{QSH}}(\kbf)
 \geq 2\int_{\mathrm{BZ}}d^2k\,|\mathbf f_{\mathrm{QSH}}(\kbf)|
 \geq 4\pi .}
 \label{eq:sm-qsh-metric-bound}
\end{equation}

In the $g_{2,6}$ WC, the in-plane spin order mixes the two spin sectors, so the topological bound in Eq.~\eqref{eq:sm-qsh-metric-bound} no longer follows from spin conservation. Nevertheless, the geometric bound in Eq.~\eqref{eq:sm-local-metric-bound} remains valid. To quantify how this bound affects the exchange energy, we define the geometric excess
\begin{equation}
 \eta(\kbf)=\operatorname{tr}g(\kbf)-2|\mathbf f(\kbf)|\geq0.
 \label{eq:sm-geometric-excess}
\end{equation}
Equation~\eqref{eq:sm-exchange-quadratic} can then be decomposed into two contributions,
\begin{equation}
 \Delta\varepsilon_{\mathrm F}(q)
 =\frac{q^2}{2Nr_s}\sum_{\kbf}^{\mathrm{BZ}}
 \left[2\Delta|\mathbf f(\kbf)|+\Delta\eta(\kbf)\right]+O(q^4),
 \label{eq:sm-quadratic-decomposition}
\end{equation}
where $\Delta$ denotes the difference between the QSH crystal and the $g_{2,6}$ WC.

At $(r_s,\lambda)=(3,1)$, using a $12\times12$ momentum mesh and 43 reciprocal lattice vectors per spin, we find that the integrated quantum metric decreases by approximately $15\%$ from the QSH crystal to the $g_{2,6}$ WC. The two contributions to the quadratic coefficient in Eq.~\eqref{eq:sm-quadratic-decomposition}, estimated using the quantum metric and Wilson-loop calculations, are
\begin{equation}
 \lim_{qa\to0^+}\frac{\Delta\varepsilon_{\mathrm F}(q)}{(qa)^2}
 =\left(\underbrace{68.59}_{\text{curvature}}
 -\underbrace{34.41}_{\text{geometric excess}}\right)\mathrm{mRy}\,a
 =34.18\,\mathrm{mRy}\,a.
 \label{eq:sm-quadratic-numerical}
\end{equation}
Thus, the significant reduction in the non-Abelian Berry curvature magnitude outweighs the increase in the geometric excess, leading to a lower Fock energy of the $g_{2,6}$ WC at small momentum transfers.

\section{Berry curvature turns the spins into the plane}
\label{sm:berry-anisotropy}

In this section, we show how Berry curvature gives rise to exchange anisotropy that favors in-plane antiferromagnetic order at both small and large $\lambda$.

\emph{Form factor.}---With Eq.~\eqref{eq:sm-hf-spinor}, the overlap of the spinors of two lower-band plane waves of spin $s$ splits into a spin-independent and a spin-dependent part,
\begin{equation}
 (\zeta^s_\pbf)^\dg\zeta^s_{\pbf'}=R(\pbf,\pbf')+is\,I(\pbf,\pbf'),\qquad
 R=\frac{1+\lambda^2\pbf\cdot\pbf'}{\mathcal N_\pbf\mathcal N_{\pbf'}},\qquad
 I=\frac{\lambda^2\,\hat z\cdot(\pbf\times\pbf')}{\mathcal N_\pbf\mathcal N_{\pbf'}},
 \label{eq:sm-form-split}
\end{equation}
with $\mathcal N_\pbf=\sqrt{1+\lambda^2p^2}$. Since $\hat z\cdot[\pbf\times(\pbf+\qbf)]=\hat z\cdot(\pbf\times\qbf)$,
\begin{equation}
 I(\pbf,\pbf+\qbf)=\frac{\mathcal N_\pbf}{\mathcal N_{\pbf+\qbf}}\,\mathbf A_\up(\pbf)\cdot\qbf=\mathbf A_\up(\pbf)\cdot\qbf+O(q^2),\qquad
 \mathbf A_\up(\pbf)=-i(\zeta^{+}_\pbf)^\dg\nabla_\pbf\zeta^{+}_\pbf=\frac{\lambda^2(-p_y,p_x)}{1+\lambda^2p^2},
 \label{eq:sm-band-berry-connection}
\end{equation}
the Berry connection of the spin-up band, $s=+1$. Its curl is the Berry curvature, $\Omega_\up(\pbf)=\partial_{p_x}A_{\up,y}-\partial_{p_y}A_{\up,x}=2\lambda^2/(1+\lambda^2p^2)^2$, with $\Omega_\up(0)=2\lambda^2$.

\emph{Orbitals with fixed moments.}---In a spin-compensated crystal with trivial bands, such as the $z$-AFM, the occupied orbitals $\phi_i$ can be chosen localized, as in Eq.~\eqref{eq:em-orbital} of the main text, where $i=1,\dots,N$ labels all occupied orbitals of the crystal, $\nu$ per unit cell, and $N$ is the number of electrons.

By Eq.~\eqref{eq:sm-form-split} the overlap density of two such orbitals is
\begin{equation}
 n_{ij}(\qbf)\equiv\bra{\phi_i}e^{-i\qbf\cdot\rbf}\ket{\phi_j}=a_{ij}\,n^R_{ij}(\qbf)+i\,b_{ij}\,n^I_{ij}(\qbf),
 \label{eq:sm-orbital-overlap}
\end{equation}
with $a_{ij}=\eta^{i\dg}\eta^j$, $b_{ij}=\eta^{i\dg}\sigma_z\eta^j$, $n^I_{ij}(\qbf)=\sum_\pbf f^*_i(\pbf)I(\pbf,\pbf+\qbf)f_j(\pbf+\qbf)$ and $n^R_{ij}$ the same sum with $R$. The Fock energy per electron of a Slater determinant of these orthonormal orbitals is
\begin{equation}
 E_{\mathrm F}=-\frac{1}{2N}\sum_{i,j=1}^{N}K_{ij}+\xi_{\mathrm M},\qquad
 K_{ij}=\frac1{\mathcal A}\sum_{\qbf\ne0}V(\qbf)\abs{n_{ij}(\qbf)}^2,
 \label{eq:sm-fock-orbitals}
\end{equation}
which is Eq.~\eqref{eq:sm-exchange-trace} written in the local orbitals. Here $K_{ij}$ is the exchange integral of the occupied orbitals $i$ and $j$, and $V$ is that of Eq.~\eqref{eq:sm-coulomb-transfer}.

\emph{The exchange integral of collinear moments.}---The moments of two orbitals are collinear when they are equal or opposite, $\hat{\mathbf n}_j=\pm\hat{\mathbf n}_i$. For opposite moments $a_{ij}=0$ and $\abs{b_{ij}}^2=1-(n^z_i)^2$, so
\begin{equation}
 K_{ij}=\big[1-(n^z_i)^2\big]K^B_{ij},\qquad
 K^B_{ij}\equiv\frac1{\mathcal A}\sum_{\qbf\ne0}V(\qbf)\abs{n^I_{ij}(\qbf)}^2{}\geq0 .
 \label{eq:sm-berry-exchange}
\end{equation}
This exchange integral vanishes for moments along $z$, where $b_{ij}=0$, and is largest in the plane.

For equal moments $a_{ij}=1$ and $b_{ij}=n^z_i$, so
\begin{equation}
 K_{ij}=K^0_{ij}+(n^z_i)^2K^B_{ij}-2n^z_i\,\mathrm{Im}\,K^\times_{ij},
 \label{eq:sm-equal-exchange}
\end{equation}
with
\begin{subequations}
\begin{align}
 K^0_{ij}&\equiv\frac{1}{\mathcal A}\sum_{\qbf\ne0}V(\qbf)\,\abs{n^R_{ij}(\qbf)}^2\geq 0, \label{eq:sm-exchange-isotropic}\\
 K^\times_{ij}&\equiv\frac{1}{\mathcal A}\sum_{\qbf\ne0}V(\qbf)\,[n^R_{ij}(\qbf)]^*n^I_{ij}(\qbf). \label{eq:sm-exchange-interference}
\end{align}
\end{subequations}
The last term of Eq.~\eqref{eq:sm-equal-exchange} is linear in $n^z_i$. It vanishes for real amplitudes, $f_i(-\pbf)^*=f_i(\pbf)$, for which $K^\times_{ij}$ is real. For real amplitudes, Eqs.~\eqref{eq:sm-berry-exchange} and~\eqref{eq:sm-equal-exchange} give Eq.~\eqref{eq:em-exchange-moments} of the main text, with $K^0_{ij}$ the constant.

The amplitudes of the $z$-AFM are nearly real at small $\lambda$, where it approaches the AFM crystal of $\lambda=0$, whose amplitudes are real. At $\lambda=0.25$, the fidelity of the $z$-AFM with the AFM crystal of $\lambda=0$, the overlap of their density matrices maximized over the symmetry operations, is at least $0.998$ on both unit cells at $r_s=2$, and the non-real part of its amplitudes is $1$ to $3\%$ of their weight, growing with $\lambda$.

For real amplitudes $f_i$ held fixed, we turn all moments from the $z$ axis into the plane. The kinetic energy does not change, because both bands have the dispersion $p^2/r_s^2$. An orbital with a real amplitude has $n^I_{ii}=0$, so its density does not depend on its moment, and the Hartree energy does not change either. By Eqs.~\eqref{eq:sm-berry-exchange} and~\eqref{eq:sm-equal-exchange}, a pair of equal moments goes from $K^0_{ij}+K^B_{ij}$ to $K^0_{ij}$ and a pair of opposite moments from $0$ to $K^B_{ij}$, so by Eq.~\eqref{eq:sm-fock-orbitals} the energy per electron changes by
\begin{equation}
 \Delta E_{\mathrm{turn}}=\frac1N\sum_{i<j}n^z_in^z_j\,K^B_{ij},
 \label{eq:sm-turn}
\end{equation}
with $n^z_i=\pm1$ before the turn, which is Eq.~\eqref{eq:em-turn} of the main text. For $\lambda p\ll1$ on the occupied momenta, the Fourier transform of $n^I_{ij}(\qbf)$ is
\begin{equation}
 n^I_{ij}(\rbf)=\lambda^2\,\hat z\cdot\big(\nabla f_i\times\nabla f_j\big)(\rbf),
 \label{eq:sm-nI-small}
\end{equation}
with $f_i(\rbf)$ the real band amplitudes in real space, so $K^B_{ij}$ and $\Delta E_{\mathrm{turn}}$ scale as $\lambda^4$. In a crystal converged self-consistently at $\lambda>0$, Eq.~\eqref{eq:sm-turn} holds only approximately. Every $z$-AFM converged at $\lambda>0$ that we tested lowers its energy when turned into the plane without further relaxation, and every ferromagnetic crystal we computed has a lower energy polarized along $z$ than polarized in the plane.

\emph{The exchange integral of arbitrary moments.}---For real amplitudes, substituting Eq.~\eqref{eq:sm-orbital-overlap} into Eq.~\eqref{eq:sm-fock-orbitals} gives the exchange integral
\begin{equation}
 K_{ij}=\tfrac12K^0_{ij}\big(1+\hat{\mathbf n}_i\cdot\hat{\mathbf n}_j\big)+K^\times_{ij}(\hat{\mathbf n}_i\times\hat{\mathbf n}_j)_z
 +\tfrac12K^B_{ij}\big(1+n^z_in^z_j-n^x_in^x_j-n^y_in^y_j\big),
 \label{eq:sm-exchange-moments}
\end{equation}
with $K^B_{ij}$ of Eq.~\eqref{eq:sm-berry-exchange} and $K^0_{ij}$ and $K^\times_{ij}$ of Eqs.~\eqref{eq:sm-exchange-isotropic} and~\eqref{eq:sm-exchange-interference}. The $K^0_{ij}$ term is isotropic in the moments, and the $K^B_{ij}$ term is anisotropic. The $K^B_{ij}$ term has the form of the second-neighbor superexchange of the Kane--Mele--Hubbard model~\cite{SM-Rachel2010}, with the opposite sign.

\emph{The gauge map.}---The argument that leads to Eq.~\eqref{eq:sm-turn} applies best at small $\lambda$, where the band amplitudes of the $z$-AFM are nearly real and the spin-dependent part $I(\pbf,\pbf')$ of the form factor is small. By Eq.~\eqref{eq:sm-form-split}, $I(\pbf,\pbf')$ grows as $\lambda^2pp'$ for $\lambda p,\lambda p'\ll1$ and tends to $\hat z\cdot(\hat\pbf\times\hat\pbf')$ for $\lambda p,\lambda p'\gg1$, with $\hat\pbf=\pbf/p$, so it is not small at large $\lambda$. There we change the gauge. We call the lower-band spinors $\zeta^s_\pbf$ of Eq.~\eqref{eq:sm-hf-spinor} the \emph{inner gauge} and define the \emph{outer gauge} $\tilde\zeta^s_\pbf=s\,e^{-is\varphi_\pbf}\zeta^s_\pbf$, with $\varphi_\pbf$ the polar angle of $\pbf$, which is singular at $\pbf=\mathbf 0$. The two are related by the gauge map
\begin{equation}
 \tilde\zeta^s_\pbf=-i\tau_y\,\zeta^{-s}_{\boldsymbol\pi_\pbf},\qquad
 \boldsymbol\pi_\pbf\equiv\frac{\pbf}{\lambda^2p^2},
 \label{eq:sm-gauge-map}
\end{equation}
with $\tau_y$ the Pauli matrix of the two orbital components. Since $\lambda\abs{\boldsymbol\pi_\pbf}=1/(\lambda p)$, the outer gauge at $\lambda p$ is the inner gauge at $1/(\lambda p)$ with the spins exchanged. The constant unitary $-i\tau_y$ leaves every overlap unchanged, so by Eq.~\eqref{eq:sm-form-split}
\begin{equation}
 (\tilde\zeta^s_\pbf)^\dg\tilde\zeta^s_{\pbf'}=R(\boldsymbol\pi_\pbf,\boldsymbol\pi_{\pbf'})-is\,I(\boldsymbol\pi_\pbf,\boldsymbol\pi_{\pbf'}),\qquad
 I(\boldsymbol\pi_\pbf,\boldsymbol\pi_{\pbf'})=\frac{\hat z\cdot(\hat\pbf\times\hat\pbf')}{\mathcal N_\pbf\mathcal N_{\pbf'}},
 \label{eq:sm-outer-form}
\end{equation}
so the spin-dependent part of the outer-gauge form factor, $-I(\boldsymbol\pi_\pbf,\boldsymbol\pi_{\pbf'})$, falls as $1/(\lambda^2pp')$ for $\lambda p,\lambda p'\gg1$. Equations~\eqref{eq:sm-berry-exchange} and~\eqref{eq:sm-turn} therefore hold in the outer gauge for orbitals with real outer-gauge band amplitudes, with a $\Delta E_{\mathrm{turn}}$ that falls as $\lambda^{-4}$.

\emph{Turning the moments of two reference states.}---To test how much of the Hartree--Fock difference $E_z-E_\parallel$ of Eq.~\eqref{eq:em-minima} of the main text the turn of Eq.~\eqref{eq:sm-turn} accounts for, we apply it to two reference states whose amplitudes are real in one of the two gauges and which are close to the Hartree--Fock $z$-AFM and QSH crystal. We build them from the antiferromagnet converged at $\lambda=0$ on the triangular $\nu=2$ unit cell, with band amplitudes $f^0_i(\pbf)$ and spinors $\eta^i$. At $\lambda>0$ we keep these amplitudes in the inner or in the outer gauge, which gives the orbitals
\begin{equation}
 \ket{\phi^{\mathrm{in}}_i}=\sum_{\pbf s}\eta^i_s f^0_i(\pbf)\,\hat c^\dg_{\pbf s}\ket{0},\qquad
 \ket{\phi^{\mathrm{out}}_i}=\sum_{\pbf s}\eta^i_s f^0_i(\pbf)\,s\,e^{-is\varphi_\pbf}\,\hat c^\dg_{\pbf s}\ket{0},
 \label{eq:sm-reference-states}
\end{equation}
with $\hat c^\dg_{\pbf s}$ creating the lower-band state of spinor $\zeta^s_\pbf$ and $\varphi_\pbf=0$ at $\pbf=\mathbf 0$. We call $\Phi_{\mathrm{in}}$ and $\Phi_{\mathrm{out}}$ their Slater determinants.\footnote{The determinants $\Phi_{\mathrm{in}}$ and $\Phi_{\mathrm{out}}$ do not depend on the choice of the occupied orbitals, because the phase $s\,e^{-is\varphi_\pbf}$ is the same for all of them and a Slater determinant depends only on the occupied space. In the calculation we therefore use the density matrix $\rho(\kbf)$ of Eq.~\eqref{eq:sm-hf-rho} of the antiferromagnet at $\lambda=0$. It is unchanged for $\Phi_{\mathrm{in}}$, and for $\Phi_{\mathrm{out}}$ it becomes $D_{\mathrm{out}}(\kbf)\rho(\kbf)D_{\mathrm{out}}(\kbf)^\dg$. The matrix $D_{\mathrm{out}}(\kbf)=\mathrm{diag}(e^{-i\varphi_{\kbf+\Gbf_m}},-e^{i\varphi_{\kbf+\Gbf_m}})$ acts on the spin-up and spin-down components and is diagonal in the plane-wave index $m$.} Both are collinear along $z$. At $(r_s,\lambda)=(2,1.5)$, $\Phi_{\mathrm{in}}$ has $C_\up=0=C_\dw$, as the $z$-AFM, and $\Phi_{\mathrm{out}}$ has $C_\up=1=-C_\dw$, as the QSH crystal.

The nonzero Chern numbers of $\Phi_{\mathrm{out}}$ come from the singularity of the outer gauge at $\pbf=\mathbf 0$, where the band amplitudes of the antiferromagnet do not vanish. Because of this singularity, the orbitals of $\Phi_{\mathrm{out}}$ are not exponentially localized, as nonzero Chern numbers require. Equation~\eqref{eq:sm-fock-orbitals} needs only orthonormal orbitals, so the exchange integrals above apply to them as well.

The Hartree--Fock $z$-AFM is close to $\Phi_{\mathrm{in}}$ at small $\lambda$, with a fidelity of at least $0.998$ at $(r_s,\lambda)=(2,0.25)$, since $\Phi_{\mathrm{in}}$ keeps the band amplitudes of the antiferromagnet at $\lambda=0$. The Hartree--Fock QSH crystal is close to $\Phi_{\mathrm{out}}$ at large $\lambda$, with a fidelity of at least $0.994$ at $r_s=1.5$ and $2$ for $\lambda=1.5$ to $8$.

Both $\Phi_{\mathrm{in}}$ and $\Phi_{\mathrm{out}}$ lower their energy when their moments are turned into the plane with the orbital amplitudes held fixed. At $r_s=2$, turning $\Phi_{\mathrm{in}}$ lowers the energy by $0.86$ times the Hartree--Fock difference $E_z-E_\parallel$ at $\lambda=0.5$. Turning $\Phi_{\mathrm{out}}$ lowers it by $0.47$ to $0.64$ times $E_z-E_\parallel$ at $\lambda=1.5$ to $5$.

\emph{Where the gauges meet.}---On the circle $\lambda p=1$ the map $\pbf\to\boldsymbol\pi_\pbf$ takes each momentum to itself, so between momenta on the circle the spin-dependent parts of the two gauges agree in magnitude. The Fermi circle of the unpolarized liquid, of radius $\sqrt2/a$, coincides with this circle at $\lambda=1/\sqrt2\approx0.71$, and the zone corners $\Kbf$ of the triangular $\nu=2$ unit cell lie on it at $\lambda=0.643$. On the triangular $\nu=2$ unit cell, the energies of the QSH crystal and the $z$-AFM cross between $\lambda=0.625$ and $0.75$ at every $r_s$ from $2$ to $8$, close to these values.

\emph{Turning the Hartree--Fock QSH crystal.}---Unlike $\Phi_{\mathrm{out}}$, the Hartree--Fock QSH crystal rises in energy when it is turned by $90^\circ$ in the outer gauge with its orbitals held fixed, at every point tested on the triangular $\nu=2$ unit cell, on the momentum mesh $12\times12$.\footnote{The fourteen points are $r_s=1.5$ with $\lambda=1.5$, $3$, $5$ and $8$, $r_s=2$ with $\lambda=0.75$, $1$, $1.5$, $2$, $3$, $5$ and $8$, and $r_s=3$ with $\lambda=0.75$, $1$ and $1.5$.} Each of its orbitals has a fixed moment along $z$,\footnote{The QSH crystal conserves $S_z$, so each occupied orbital can be chosen purely spin-up or purely spin-down.} so Eqs.~\eqref{eq:sm-berry-exchange} and~\eqref{eq:sm-equal-exchange} apply, with $K^0_{ij}$, $K^B_{ij}$ and $K^\times_{ij}$ built from the outer-gauge amplitudes and the form factor of Eq.~\eqref{eq:sm-outer-form}. The $K^B_{ij}$ terms of Eq.~\eqref{eq:sm-turn} still favor in-plane moments. A small non-real part of the outer-gauge amplitudes makes the linear term $-2n^z_i\,\mathrm{Im}\,K^\times_{ij}$ of Eq.~\eqref{eq:sm-equal-exchange} nonzero. The turn removes the term, which raises the energy by more than the $K^B_{ij}$ terms lower it.

At $(r_s,\lambda)=(3,1)$ the turn changes the energy per electron, in mRy, by\stepcounter{footnote}%
\begin{equation*}
\begin{tabular}{l@{\qquad}r}
\hline\hline
Hartree & $+1.20$\\
sum of $K^B_{ij}$, equal moments\footnotemark[\value{footnote}] & $+39.08$\\
sum of $K^B_{ij}$, opposite moments\footnotemark[\value{footnote}] & $-41.94$\\
linear term\footnotemark[\value{footnote}] & $+6.67$\\
\hline
total & $+5.00$\\
\hline\hline
\end{tabular}
\end{equation*}
\footnotetext[\value{footnote}]{The QSH crystal has one occupied Bloch orbital per spin at each $\kbf$, so $i$ and $j$ run over the momenta $\kbf$ of the mesh. With $i,j\in{\uparrow}$ ($\downarrow$) the spin-up (spin-down) orbitals, Eqs.~\eqref{eq:sm-fock-orbitals}, \eqref{eq:sm-berry-exchange} and~\eqref{eq:sm-equal-exchange} give the $K^B_{ij}$ terms of equal and of opposite moments and the linear term,
\begin{equation*}
\Delta E^B_{\mathrm{eq}}=\frac1{2N}\Big(\sum_{i,j\in\uparrow}+\sum_{i,j\in\downarrow}\Big)K^B_{ij},\qquad
\Delta E^B_{\mathrm{op}}=-\frac1N\sum_{i\in\uparrow,\,j\in\downarrow}K^B_{ij},\qquad
\Delta E^\times=-\frac1N\Big(\sum_{i,j\in\uparrow}-\sum_{i,j\in\downarrow}\Big)\mathrm{Im}\,K^\times_{ij},
\end{equation*}
which are the second, third and fourth rows of the table. The terms of $\Delta E^B_{\mathrm{eq}}$ and $\Delta E^B_{\mathrm{op}}$ with $i\neq j$ are those of Eq.~\eqref{eq:sm-turn}. Each double sum is a trace over the occupied states of the spins it involves, so it does not depend on the choice of orbitals within them. The Hartree, $K^B_{ij}$ and linear terms add up to the energy change of the turned crystal computed directly.}%
The one-body energy does not change. The Hartree energy rises because the density of an orbital with a non-real amplitude depends on its moment. The two $K^B_{ij}$ sums nearly cancel and favor in-plane moments. The linear term of Eq.~\eqref{eq:sm-equal-exchange} reverses the sign, although the part of the outer-gauge Bloch amplitudes that violates $f_{-\kbf}(-\pbf)^*=f_{\kbf}(\pbf)$, up to a phase at each $\kbf$, carries only $0.54\%$ of the occupied weight. The other thirteen points show the same rise, by $0.006$ to $4.2$~mRy.

\section{Zone-edge model}
\label{sm:zone-edge}

In this section, we motivate the zone-edge model by examining the momentum dependence of the Fock-energy difference between the two triangular spin-textured WCs and show how the model reproduces their spin composition.

\enlargethispage{-2\baselineskip}%
\emph{The model.}---The zone-edge model of the main text retains thirteen plane waves $\ket{\pbf,s}$ per spin [Eq.~\eqref{eq:sm-basis}], one at the zone center, six at the corners, and six at the edge midpoints. The three-patch model of Ref.~\cite{SM-Soejima2024} keeps the seven at $\Gamma$ and the corners, whereas the reduced model of Ref.~\cite{SM-Dong2024} includes only the six at the corners. Three of the corners are equivalent to $\Kbf$ and three to $\Kbf'=-\Kbf$, and the six midpoints form three equivalent pairs $\pm\Mbf_\alpha$, $\alpha=1,2,3$, with $\Mbf\equiv\Mbf_1$. A Slater determinant with $\nu=2$ fills two orbitals at each of the six crystal momenta $\{\Gamma,\Kbf,\Kbf',\Mbf_1,\Mbf_2,\Mbf_3\}$. At each of these six crystal momenta, the plane waves have the same band energy, so every determinant has the same kinetic energy, and every energy difference between determinants comes from the interaction and scales as $1/r_s$ at fixed $\lambda$.

At $\Gamma$, both available plane waves are occupied in every determinant and contribute a uniform charge density. Since $I(\mathbf 0,\pbf)=0$ and $R(\mathbf 0,\pbf)=1/\mathcal N_\pbf$, their exchange with an orbital whose plane waves have momentum $\pbf$ is $V(\pbf)/(\mathcal A\mathcal N_\pbf^2)$. All plane waves at one crystal momentum have the same $\abs{\pbf}$, so this exchange is the same for every orbital there, and the plane waves at $\Gamma$ drop out of every energy difference.

\emph{The $g_{m,6}$ determinants.}---A $g_{m,6}$ determinant, with $m=2$ or $-6$, is invariant under $g_{m,6}$ of Eq.~\eqref{eq:sm-wc-rotations} about the origin $\rbf_0$ and under $\Theta$ (Sec.~\ref{sm:spin-textured}). It fills at $\Kbf$ and $\Mbf$ the orbitals
\begin{equation}
 \begin{gathered}
 \ket{\psi_K}=\cos\tfrac{\vartheta_K}{2}\,\ket{\tilde\Kbf_l,\up}+e^{i\chi_K}\sin\tfrac{\vartheta_K}{2}\,\ket{\tilde\Kbf_{l-6/m},\dw},\\
 \ket{\psi_M}=\cos\tfrac{\vartheta_M}{2}\,\ket{\tilde\Mbf_+,\up}+e^{i\chi_M}\sin\tfrac{\vartheta_M}{2}\,\ket{\tilde\Mbf_-,\dw},\\
 \ket{\tilde\Kbf_l,s}=\frac{1}{\sqrt3}\sum_{n=0}^{2}\omega^{-ln}\,\mathcal R^n_{2\pi/3}\ket{\Kbf,s},\qquad
 \ket{\tilde\Mbf_\pm,s}=\frac{\ket{\Mbf,s}\pm\ket{-\Mbf,s}}{\sqrt2},
 \end{gathered}
 \label{eq:sm-ze-mixing-K}
\end{equation}
and their partners under $\Theta$. Here $\vartheta_K$ and $\vartheta_M$ are the \emph{spin-mixing angles}, $\chi_K$ and $\chi_M$ the phases, and $\omega\equiv e^{2\pi i/3}$. The angular momentum index $l=0,1,2$ is defined modulo $3$.

We first show how symmetry constrains the occupied orbitals at $\Kbf$ to take the form of Eq.~\eqref{eq:sm-ze-mixing-K}.
The state $\ket{\tilde\Kbf_l,s}$ has the eigenvalue $\omega^l$ of $\mathcal R_{2\pi/3}$ about $\rbf_0$. The threefold element $g_{m,6}^2=U_z(4\pi/m)\mathcal R_{2\pi/3}$ maps $\Kbf$ onto itself, so the filled orbitals at $\Kbf$ can be chosen as its eigenstates. The eigenvalue of $g_{m,6}^2$ is $\omega^l e^{-2\pi i/m}$ on $\ket{\tilde\Kbf_l,\up}$ and $\omega^{l'}e^{2\pi i/m}$ on $\ket{\tilde\Kbf_{l'},\dw}$. The two agree only for $l'\equiv l-6/m$, so each eigenstate mixes $\ket{\tilde\Kbf_l,\up}$ only with $\ket{\tilde\Kbf_{l-6/m},\dw}$.

Since $\Theta$ commutes with $\mathcal R_{2\pi/3}$ and $\Theta^2=-1$, it maps $\ket{\tilde\Kbf_l,\up}$ to $a\ket{\tilde\Kbf_{-l},\dw}$ and $\ket{\tilde\Kbf_l,\dw}$ to $-a\ket{\tilde\Kbf_{-l},\up}$, with a phase factor $a$ independent of $l$. The density matrix at $\Kbf$, filled by $\ket{\psi_K}$ and $\Theta\ket{\psi_K}$, and its block that couples the two spins are
\begin{equation}
 \rho_{\Kbf}=\ket{\psi_K}\bra{\psi_K}+\Theta\ket{\psi_K}\bra{\psi_K}\Theta^{-1},\qquad
 \rho^{\up\dw}_{\Kbf}=P_\up\,\rho_{\Kbf}\,P_\dw,
 \label{eq:sm-ze-density-K}
\end{equation}
with $P_s$ the projector onto spin $s$. The block is therefore
\begin{equation}
 \rho^{\up\dw}_{\Kbf}=\tfrac12\sin\vartheta_K\,e^{-i\chi_K}\big(\ket{\tilde\Kbf_l,\up}\bra{\tilde\Kbf_{l-6/m},\dw}-\ket{\tilde\Kbf_{6/m-l},\up}\bra{\tilde\Kbf_{-l},\dw}\big).
 \label{eq:sm-ze-coherence-K}
\end{equation}
If $l-6/m\equiv-l$, then also $l\equiv6/m-l$, so the two terms are the same operator and cancel. The spin-off-diagonal element $\rho^{\up\dw}_{\Kbf}$ then vanishes for every $\vartheta_K$, and the determinant is collinear along $z$ at $\Kbf$. This happens for $l=0$ at $m=2$ and $l=1$ at $m=-6$.

For the other two values of $l$, the two terms couple different states, so $\rho^{\up\dw}_{\Kbf}\ne0$ for $0<\vartheta_K<\pi$. These two values fill the same orbitals at $(\vartheta_K,\chi_K)$ and $(\pi-\vartheta_K,\chi_K+\pi)$, and we take $l=1$ for $m=2$ and $l=0$ for $m=-6$, with $0\le\vartheta_K\le\pi$.\looseness=-1

We next derive the corresponding form of the occupied orbitals at $\Mbf$.
The twofold element $g_{m,6}^3=U_z(-\pi)\mathcal R_\pi$, the same for both $m$, has the eigenvalue $i$ on $\ket{\tilde\Mbf_+,\up}$ and $\ket{\tilde\Mbf_-,\dw}$, and $\Theta$ maps this eigenspace onto that of $-i$, so every $g_{m,6}$ determinant fills $\ket{\psi_M}$ and $\Theta\ket{\psi_M}$. The occupied orbitals at $\Kbf'$ are obtained from those at $\Kbf$ by applying $g_{m,6}$, and those at $\Mbf_2$ and $\Mbf_3$ from those at $\Mbf_1$ by successive applications of $g_{m,6}$. Both orbitals at $\Gamma$ are filled. Minimizing the energy over the angles and phases gives the lowest $g_{2,6}$ and $g_{-6,6}$ determinants of the zone-edge model. At $\vartheta_K=\vartheta_M=0$ the determinant is collinear along $z$.

\emph{The collinear determinants.}---To determine the lowest-energy collinear state, we relax the sixfold symmetry constraint $g_{m,6}$ and consider Slater determinants with spins collinear along $z$ that preserve $\Theta$ and $\mathcal R_{2\pi/3}$. The occupied spin-up orbitals at $\Kbf$ and $\Kbf'$ are $\ket{\tilde\Kbf_l,\up}$ and $\ket{\tilde\Kbf'_{l'},\up}$, respectively. The latter is constructed by replacing $\Kbf$ with $\Kbf'$ in Eq.~\eqref{eq:sm-ze-mixing-K}. The independent labels $l,l'\in\{0,1,2\}$ give nine such determinants, with $C_\up\equiv-(l+l')$ modulo $3$~\cite{SM-Fang2012}, which is $0$ for the $z$-AFM and $\pm1$ for the QSH crystal.

In each of them, the spin-up orbital at $\Mbf$ is the superposition of $\ket{\Mbf,\up}$ and $\ket{-\Mbf,\up}$ that minimizes the energy, and its images under $\mathcal R_{2\pi/3}$ fill the other midpoints. The lowest of the nine is the $z$-AFM below $\lambda=0.67$ and the QSH crystal above. The lowest $g_{m,6}$ minimum lies below both collinear determinants at every $\lambda$ from $0.1$ to $16$. To characterize the $\lambda$ dependence of this energy difference, we write $E_z-E_\parallel\propto\lambda^\alpha$. We find $\alpha=3.90$ between $\lambda=0.1$ and $0.125$ and $\alpha=-3.99$ between $\lambda=12$ and $16$, consistent with the $\lambda^4$ and $\lambda^{-4}$ scaling laws, respectively, in Fig.~\ref{fig:em-zone-edge}(a) of the main text.

\emph{Spin composition of the Hartree--Fock WCs.}---We project the two filled orbitals of each Hartree--Fock WC at $\Kbf$ and at each $\Mbf_\alpha$ onto the orbitals of the model at that crystal momentum and orthonormalize them. At each $(r_s,\lambda)$ we use the largest of our meshes that contains $\Kbf$ and $\Mbf_\alpha$, $18\times18$ or $12\times12$. Every projected determinant is a $g_{m,6}$ determinant with the orbitals of Eq.~\eqref{eq:sm-ze-mixing-K}, whose components give $\vartheta_K$ and $\vartheta_M$. These are the markers of Fig.~\ref{fig:em-zone-edge}(c) of the main text.

\begin{figure}[tbp]
\centering
\includegraphics{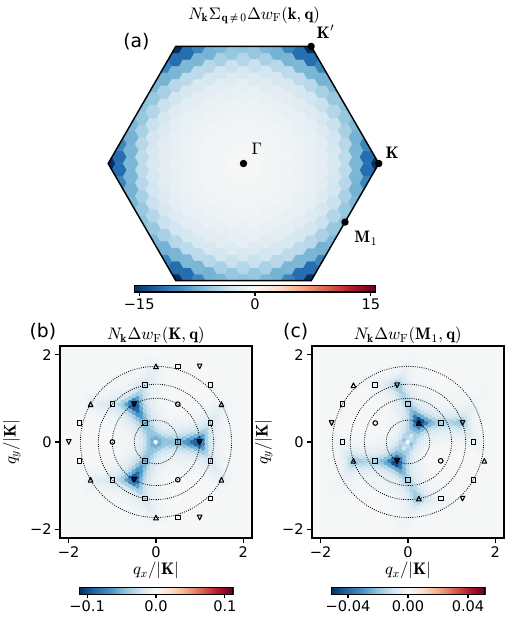}
\caption{\textbf{Fock-energy maps on the triangular $\nu=2$ unit cell.} $N_\kbf\Delta w_{\mathrm F}$ of the self-consistent Hartree--Fock WCs at $(r_s,\lambda)=(1.5,4)$ on the $18\times18$ mesh, in mRy, summed over $\qbf$ (a) and against $\qbf$ at $\Kbf$ (b) and $\Mbf_1$ (c). Here $N_\kbf$ denotes the number of crystal momenta in the BZ mesh. Markers: transfers of the model between plane waves at $\Gamma$ (circles), the zone corners (triangles) and the edge midpoints (squares); dotted circles: $\abs{\qbf}=\abs{\Kbf}/2$, $\abs{\Kbf}$, $\sqrt7\abs{\Kbf}/2$, $\sqrt3\abs{\Kbf}$.}
\label{fig:sm-fock-maps}
\end{figure}

\emph{Validity justification of the model.}---For each self-consistent Hartree--Fock WC, we define the momentum-resolved Fock energy as
\begin{equation}
 w_{\mathrm F}(\kbf,\qbf)
 =-\frac{V(\qbf)}{2N\mathcal A}
 \mathrm{Tr}\!\left[\rho(\kbf)\Lambda(\qbf,\kbf)\rho([\kbf+\qbf])\Lambda^\dg(\qbf,\kbf)\right],
 \label{eq:sm-fock-resolved}
\end{equation}
such that Eq.~\eqref{eq:sm-exchange-trace} reads
\begin{equation}
 E_{\mathrm F}=\sum_{\kbf}^{\mathrm{BZ}}\sum_{\qbf\ne\mathbf 0}
 w_{\mathrm F}(\kbf,\qbf)+\xi_{\mathrm M}.
 \label{eq:sm-fock-resolved-sum}
\end{equation}
We denote the difference between the two spin-textured WCs by
\begin{equation}
 \Delta w_{\mathrm F}(\kbf,\qbf)
 =w_{\mathrm F}^{g_{-6,6}}(\kbf,\qbf)
 -w_{\mathrm F}^{g_{2,6}}(\kbf,\qbf).
 \label{eq:sm-fock-resolved-difference}
\end{equation}
Summed over $\qbf$, $\Delta w_{\mathrm F}$ comes mostly from $\kbf$ near the zone corners and edge midpoints [Fig.~\ref{fig:sm-fock-maps}(a)]. At the corner $\Kbf$ it is largest on the corner-to-corner transfer of the zone-edge model, and at the midpoint $\Mbf_1$ on the transfers to its two neighboring corners [Fig.~\ref{fig:sm-fock-maps}(b, c)]. The model therefore contains the transfers that carry the Fock-energy difference between the two spin-textured WCs.

\begin{SupplementBibliography}
\end{SupplementBibliography}

\end{document}